\documentclass[12pt,oneside]{article}
\usepackage[letterpaper,margin=1.25in]{geometry}
\usepackage{amsmath,amssymb,amsthm}
\usepackage{setspace}
\usepackage[svgnames]{xcolor}
\usepackage{tikz}
\usepackage{float}
\usepackage[authoryear,round]{natbib}
\usepackage[pdftitle={Robust Full Surplus Extraction}]{hyperref}
\hypersetup{colorlinks,breaklinks,naturalnames,citecolor=DarkBlue,urlcolor=red,linkcolor=DarkBlue,
pdfauthor={Wenhao Li},
pdfsubject={Robust surplus extraction with an informed benevolent agent},
pdfkeywords={Robust monopoly pricing; benevolent agents; full surplus extraction; D42; D81; D82; D86},
pdflang={en-US},pdfdisplaydoctitle=true}
\newtheorem{theorem}{Theorem}

\newtheorem{lemma}{Lemma}

\newcommand{\one}{\mathbf 1}

\newcommand{\BR}{\operatorname{BR}}

\newcommand{\shead}[1]{\paragraph{#1.}}
\title{\fontsize{17.28}{22}\selectfont Robust Full Surplus Extraction}
\author{Wenhao Li\thanks{HKU Business School, The University of Hong Kong. Email: \href{mailto:wenhao.econ@gmail.com}{wenhao.econ@gmail.com}. I used OpenAI's ChatGPT to assist in developing and checking mathematical arguments, reviewing the literature, and polishing the manuscript. I take full responsibility for the content of this paper.}}
\date{December 14, 2026}
\begin{document}
\hypersetup{hypertexnames=false}
\maketitle
\begin{abstract}
In a robust monopoly pricing problem, how much more surplus can the monopolist extract by contracting with an agent who knows demand and cares about consumer surplus? We show that she can extract almost as much as if the agent revealed demand for free and paid the monopolist his full valuation of the resulting consumer surplus, for every demand curve and in \emph{every equilibrium}. This payoff approaches the entire gains from trade as the agent's weight on consumer surplus approaches that on monetary transfers. Interestingly, the monopolist may refuse to learn demand before contracting, even if learning is free.
\end{abstract}
\vspace{0.5em}

\thispagestyle{empty}
\clearpage
\setcounter{page}{1}
\section{Introduction}\label{sec:introduction}

Consider a standard robust monopoly pricing problem. A monopolist faces a continuum of consumers and wants to set the price of her product.\footnote{For simplicity, we assume that marginal cost is zero and that each consumer has unit demand and purchases the product if her valuation weakly exceeds the price.} She knows only that consumers' valuations lie in a bounded interval, say $[\underline v,1]$. How much profit can she guarantee relative to what she could earn if she knew the demand curve in this market? \citet[Theorem~2.1]{hr} show that the monopolist can guarantee a fraction $1/[1+\log(1/\underline v)]$ of her informed monopoly profit, but no more.\footnote{\citet{em} obtain the corresponding bound for finite price grids as the grid becomes dense.} This guarantee can be quite modest when the range of possible valuations is large.

To overcome her informational disadvantage, the monopolist might seek help from someone who knows her consumers well. Government agencies, nonprofit organizations, and consumer associations, for instance, often possess extensive information about the populations they serve. However, their interests differ from those of the monopolist. Because they care about consumer welfare, they may be reluctant to share information that the monopolist could use to extract surplus from consumers. The monopolist may therefore need to compensate them for their information. On the other hand, precisely because these organizations care about consumers, they may themselves be willing to pay the monopolist in exchange for lower prices. Consider Gavi, a global health organization that collects information about vaccine demand to inform procurement and supply decisions. Under its pneumococcal Advance Market Commitment, Gavi and its partners provide additional funding to vaccine manufacturers in exchange for long-term commitments to affordable vaccine prices.\footnote{See Gavi's \href{https://www.gavi.org/our-work/market-shaping/vaccine-demand-forecasting}{vaccine demand forecasting activities} and its \href{https://www.gavi.org/investing-gavi/innovative-financing/pneumococcal-advance-market-commitment-amc/how-it-works}{Pneumococcal Advance Market Commitment}.} This paper asks how much the monopolist can gain from contracting with an informed agent who cares about both consumer surplus and monetary transfers.

Our model extends the robust monopoly pricing problem by allowing the monopolist to contract with the agent. If the agent accepts the contract, the monopolist can set the price based on the agent's report, and monetary transfers between them can depend on the report, the realized price, and sales. If the agent rejects the contract, the monopolist must price the product herself, taking into account what the agent's rejection reveals about demand. We evaluate a contract by what it guarantees the monopolist across all possible demand curves and all equilibria.

Our main result shows that the monopolist can guarantee almost as much profit as she could obtain if the agent were to reveal the demand curve for free and, in addition, pay the monopolist an amount equal to his valuation of the consumer surplus generated. Although no contract attains this upper bound in every market and every equilibrium, a single contract can come arbitrarily close to it simultaneously across all markets and all equilibria. An immediate implication of this result is that the more the agent cares about consumer surplus, the more surplus the monopolist can extract. As the agent's weight on consumer surplus approaches that on monetary transfers, the monopolist can come arbitrarily close to extracting the entire gains from trade in every market.

Why would the agent agree to such a contract? The monopolist cannot simply threaten to charge a high price if the agent rejects. Under our contract, however, the monopolist can credibly charge the highest possible price following rejection because the agent rejects only when all consumers have the highest possible valuation. Since this price leaves consumers with no surplus in any market, the agent is willing to accept the contract in all other markets in exchange for an arbitrarily small positive payoff.

A serious concern, however, is that rejection may be self-reinforcing. If the agent rejects in sufficiently many markets, the monopolist learns little about demand from rejection and may find it optimal to charge low prices. The resulting consumer surplus may, in turn, justify rejection in precisely those markets, thereby sustaining an alternative equilibrium unfavorable to the monopolist. The key to our result is to carefully design the agent's acceptance payoffs across markets so as to rule out all such alternative equilibria.

Once the agent accepts the contract, the monopolist effectively sells the pricing rights to him for a fee. Since the agent receives sales revenue and cares about consumer surplus, he chooses a price that maximizes the weighted sum of the two. The monopolist sets the fee close to this maximized weighted sum. The agent therefore has an incentive to misrepresent demand to pay a lower fee. To induce valid demand predictions, the monopolist occasionally tests the agent's predictions about demand by randomizing over prices and observing realized sales, imposing severe penalties for incorrect predictions.

A further implication of our result is that the monopolist may prefer not to learn demand before contracting with the agent, even if she could do so for free. If the monopolist knows demand, she charges a monopoly price following any rejection that occurs in equilibrium. To induce participation in every equilibrium, she must therefore leave the agent a payoff at least as large as his valuation of the consumer surplus generated at that price. By contrast, our uninformed monopolist can leave the agent with an arbitrarily small payoff. Thus, in any market in which the unique monopoly price generates positive consumer surplus, the monopolist can earn strictly more by remaining uninformed.

\shead{Related Literature}

Our paper contributes to the literature on monopoly pricing without priors. \citet{bs} study this problem under the minimax regret criterion, while \citet{em} and \citet{hr} characterize the maximal fraction of informed monopoly profit that the monopolist can guarantee by randomizing over prices. We study how much more surplus the monopolist can extract by contracting with an agent who knows demand and cares about consumer surplus.

\citet{segal} shows that an uninformed monopolist can approach her informed monopoly profit by eliciting consumers' valuations and using them to estimate demand as the number of consumers grows. We show that, in the presence of a benevolent agent, the monopolist can do substantially better and, more importantly, may refuse to learn demand before contracting even if learning is free. Our paper is thus concerned not only with overcoming the monopolist's informational disadvantage but also with exploiting it. \citet*{fhl} show that a monopolist with access to a single independent sample can improve her revenue guarantee by exploiting a buyer's knowledge of her own valuation distribution, but cannot guarantee her informed monopoly profit uniformly over distributions. A related contribution in the auction literature is \citet{cr}, who show how an uninformed seller can exploit bidders' knowledge of other bidders' valuation distributions to sustain a revenue-maximizing equilibrium. In contrast, our informed agent does not compete with consumers for the good but cares about their surplus.

Our paper also relates to the literature on full surplus extraction \citep{cm85,cm88,mr}, which exploits correlation in agents' private information to extract their informational rents. In our setting, the main obstacle to surplus extraction is not truthful reporting but participation: the agent could obtain substantial surplus if he rejected the contract in every market. In addition, we study robust surplus extraction, requiring near-full extraction for every demand curve and in every equilibrium.

One of the key ingredients of our mechanism relates to the literature on endogenous outside options, which recognizes that the information conveyed by an agent's rejection can alter his outside option \citep*{cp95,cp11,jps}. In our setting, the information revealed by rejection makes charging a high price credible. Our main contribution is to show how this economic force can be exploited to design a contract that achieves near-full surplus extraction for every demand curve and in every equilibrium of a robust monopoly pricing problem with a benevolent agent.

\section{Model}\label{sec:model}
\subsection{Environment}\label{sec:environment}
A monopolist sells a product at zero marginal cost to a unit mass of consumers, each demanding at most one unit. Consumers' valuations \(v\) are distributed according to a cumulative distribution function \(F\) on \([\underline v,1]\), where \(0<\underline v<1\). Let $\mathcal F$ denote the class of all Borel probability distributions on $[\underline v,1]$. A consumer with valuation \(v\) who purchases the product at price \(p\) obtains utility \(v-p\); otherwise, she obtains zero. She purchases if and only if \(v\ge p\). At a uniform price \(p\in[\underline v,1]\), demand, monopoly profit, and aggregate consumer surplus are given by
\begin{equation}
 \begin{aligned}
 D_F(p)&=\Pr_F(v\ge p)=1-F(p-),\\
 \pi_F(p)&=pD_F(p),\\
 CS_F(p)&=\int_p^1 D_F(u)\,du.
 \end{aligned}
 \label{eq:primitives}
\end{equation}
Here $F(p-)=\Pr_F(v<p)$, with $F(\underline v-)=0$.
Let
\[
 \pi_F^*=\max_{p\in[\underline v,1]}\pi_F(p)
\]
denote the profit the monopolist could earn if she knew \(F\). The monopolist, however, does not know \(F\). She knows only that \(F\in\mathcal F\) and has no prior over \(\mathcal F\).

\subsection{Robust Monopoly Pricing}\label{sec:robust-pricing}
Suppose first that the monopolist sells directly to consumers. She can commit to a randomized pricing policy \(G\in\Delta([\underline v,1])\), under which a price is drawn according to \(G\) and charged to all consumers. Her expected profit in market \(F\) is
\[
 \pi_F(G)=\int_{[\underline v,1]}\pi_F(p)\,dG(p).
\]
The monopolist evaluates a pricing policy by the fraction of informed direct-selling profit she guarantees in every possible market. Equivalently, she minimizes the largest proportional profit loss from not knowing $F$.\footnote{This is the competitive-ratio, or minimax-relative-regret, criterion; see \citet{weber}.} Her optimal guarantee is
\begin{equation}
 \max_{G\in\Delta([\underline v,1])}\ \inf_{F\in\mathcal F}
                  \frac{\pi_F(G)}{\pi_F^*}.
 \label{eq:direct-value}
\end{equation}
Can the monopolist improve upon this guarantee by contracting with an agent who knows \(F\)?

\subsection{Contracting with an Informed Agent}\label{sec:informed-agent}
The monopolist has access to an agent who privately observes \(F\). The agent cares not only about monetary transfers but also about consumer surplus. At a price \(p\) and a transfer \(T\) from the monopolist to the agent, their respective payoffs are \(\pi_F(p)-T\qquad\text{and}\qquad T+\lambda CS_F(p)\), where \(\lambda\in(0,1)\) is common knowledge. Both parties are risk neutral, and transfers of either sign are enforceable. Importantly, the agent cares about consumer surplus even if he does not contract with the monopolist.

The sum of the monopolist’s and the agent’s payoffs at price $p$ is $\pi_F(p)+\lambda CS_F(p)$. Let
\[W_F=\max_{p\in[\underline v,1]}\bigl\{\pi_F(p)+\lambda CS_F(p)\bigr\}\]
denote their maximum joint payoff in market $F$.

A contract specifies a message space \(Z\) and, for each message \(z\in Z\), a pricing policy \(G_z\in\Delta([\underline v,1])\) and a transfer function \(T_z(p,q)\), where \(p\) is the realized price and \(q\) is the realized sales quantity.\footnote{Throughout, we impose measurability and integrability conditions on mechanisms and assume that the agent's payoff conditional on acceptance attains a maximum over available reports. A randomized reporting strategy is admissible only if, in the agent's market, it induces a finite expected absolute transfer.} The timing is as follows:
\begin{enumerate}
 \item The monopolist offers a contract.
 \item The agent, knowing \(F\), accepts or rejects the contract.
 \item If the agent accepts, he sends a message \(z\). A price \(p\) is drawn according to \(G_z\) and charged to all consumers. The monopolist observes sales quantity \(q=D_F(p)\), and the transfer \(T_z(p,q)\) is made.
 \item If the agent rejects, the monopolist chooses a pricing policy and sells directly to consumers.
\end{enumerate}
Sales quantity is observed without noise and is publicly verifiable, but demand at prices that are not charged remains unknown. The monopolist can commit to the terms of a contract but cannot commit to her pricing policy following rejection.

\subsection{Equilibrium and Objective}\label{sec:equilibrium}
An equilibrium specifies the agent's participation and reporting strategies for each \(F\in\mathcal F\), and the monopolist's pricing policy following rejection. Let \(\mathcal R\subseteq\mathcal F\) denote the set of valuation distributions under which the agent rejects with positive probability. Upon rejection, the monopolist learns that \(F\in\mathcal R\). Whenever \(\mathcal R\) is nonempty, sequential optimality requires her continuation pricing policy \(G\) to satisfy
\begin{equation}
 G\in\BR(\mathcal R)
 :=\arg\max_{\widetilde G\in\Delta([\underline v,1])}\ \inf_{F\in\mathcal R}
       \frac{\pi_F(\widetilde G)}{\pi_F^*}.
 \label{eq:br}
\end{equation}
The monopolist thus uses the same robust criterion before and after rejection, updating the set of possible valuation distributions rather than a Bayesian posterior. Since $\pi_F^*\ge\underline v>0$ and $\pi_F$ is bounded and upper semicontinuous, the objective in \eqref{eq:br} is upper semicontinuous on the weakly compact set of pricing policies and attains its maximum. If \(\mathcal R=\varnothing\), the continuation pricing policy is unrestricted. Given the monopolist's continuation pricing policy, the agent's participation and reporting decisions maximize his expected payoff.

We restrict attention to mechanisms that admit an equilibrium.\footnote{Equilibrium need not exist for every mechanism.%
% See Appendix~\ref{app:nonexistence} for an example.
}

Informed direct-selling profit need not be an upper bound on what the monopolist can earn from contracting, as the agent may be willing to pay the monopolist to charge a lower price. However, since the agent can always reject the contract and obtain a nonnegative payoff, the monopolist’s expected net profit in any market $F$ and any equilibrium cannot exceed $W_F$.

Can the monopolist design a mechanism that guarantees $W_F$ in every market and every equilibrium? If not, can she guarantee arbitrarily close to $W_F$ simultaneously in all markets?

\section{The Value of an Informed Agent}\label{sec:value}

How much can the monopolist gain from contracting with an informed agent? At first glance, the agent's information may appear to be of limited value, particularly when $\lambda$ is close to one and the agent places considerable weight on consumer surplus. Not only may the agent misrepresent demand to induce lower prices, but he may also refuse to participate altogether if doing so induces the monopolist to charge lower prices.

For $x\in[\underline v,1]$, define $\beta(x):=1/[1+\log(1/x)]$. Without an agent, \citet[Theorem~2.1]{hr} show that the optimal direct-selling guarantee over the full market class is
\[\beta(\underline v)=\frac{1}{1+\log(1/\underline v)}.\]
\citet{em} obtain the corresponding bound for finite price grids as the grid becomes dense.
This guarantee approaches zero as $\underline v$ approaches zero. Our first result shows that contracting with an informed agent allows the monopolist not only to overcome her informational disadvantage but also to extract additional profit from the agent's willingness to pay for lower prices.

\begin{theorem}\label{thm:value}
No contract guarantees the monopolist a payoff of \(W_F\) in every market \(F\in\mathcal F\) and every equilibrium. However, for every \(\alpha\in(0,1)\), there exists a contract that admits an equilibrium and guarantees the monopolist a payoff of at least \(\alpha W_F\) in every market \(F\in\mathcal F\) and every equilibrium.
\end{theorem}

The theorem identifies the joint payoff of the monopolist and the agent as the limit of what the monopolist can guarantee in every market. Despite not knowing the valuation distribution and having to contract with an agent whose preferences differ from her own, the monopolist can extract arbitrarily close to the entire joint payoff.

The impossibility of exact extraction follows from a simple argument. 

\begin{proof}[Proof of the first part]
Suppose a contract guarantees the monopolist the entire joint payoff in every market and every equilibrium. Since the agent can always reject the contract and obtain a nonnegative payoff, his equilibrium payoff must be zero in every market. It follows that he cannot obtain a strictly positive payoff from accepting the contract in any market. But then there exists an equilibrium in which the agent rejects the contract in every market, and the monopolist optimally adopts the pricing policy she would have chosen in the absence of the agent. In this equilibrium, the monopolist obtains only \(\beta(\underline v)<1\) in market \(\delta_1\), whereas \(W_{\delta_1}=1\).
\end{proof}

We devote the remainder of this section to explaining the construction underlying the second part of the theorem. The formal proof is relegated to Appendix~\ref{app:theorem-1}.

The second part of the theorem is considerably more involved. To establish it, we must address two incentive problems: the agent's reporting incentives after accepting the contract and his participation incentives before accepting it. As we will see, the instruments we use to address the latter introduce additional difficulties in addressing the former.

\shead{Selling the pricing rights}

The monopolist can sell the pricing rights to the agent at a fixed fee. Since the agent receives sales revenue and cares about consumer surplus, he would choose a price that maximizes their joint payoff. The monopolist could then extract almost the entire joint payoff by charging a fee close to \(W_F\), provided that the agent's payoff from rejecting the contract is sufficiently small.

The difficulty is that the monopolist does not know the valuation distribution and hence does not know how much to charge for the pricing rights. To overcome this difficulty, the monopolist allows the agent to qualify for different fees by making verifiable predictions about demand. To qualify for a particular fee, the agent must provide a finite list of prices and intervals containing the corresponding sales quantities. These predictions must be sufficient to establish that the fee is appropriate for his market.

The monopolist occasionally charges one of the test prices and compares realized sales with the agent's predictions. By imposing sufficiently severe penalties for incorrect predictions, the monopolist can induce the agent to provide valid predictions while sacrificing arbitrarily little joint payoff.

Importantly, in markets with heterogeneous consumer valuations, other than an auxiliary market introduced below, the agent need not report the entire valuation distribution. He need only provide enough information to justify the fee he pays. The monopolist thus exploits the agent's knowledge of the valuation distribution without necessarily acquiring that knowledge herself.

This construction allows the monopolist to control the agent's acceptance payoff across markets. In particular, by varying the fee that the agent pays for the pricing rights, the monopolist can leave him with different payoffs in different markets. We next explain how the monopolist uses this flexibility to address the agent's participation incentives.

\shead{The difficulty of inducing participation}

The agent's willingness to accept the contract depends on the monopolist's pricing policy following rejection. Since the monopolist does not know the valuation distribution, her optimal continuation pricing policy depends on the set of markets in which the agent rejects. This creates an interdependence between the agent's participation decisions across markets.

It is relatively easy to construct a contract that extracts almost the entire joint payoff in one equilibrium. Suppose the agent rejects the contract if and only if all consumers have valuation one. Following rejection, the monopolist knows that she faces market \(\delta_1\) and optimally charges price one. Since charging price one generates no consumer surplus in any market, the agent is willing to accept a contract that leaves him with an arbitrarily small positive payoff. The monopolist can therefore charge a fee close to \(W_F\) in every market other than \(\delta_1\), while extracting the entire joint payoff in market \(\delta_1\) by charging price one.

The difficulty is that the same contract may admit other equilibria. Suppose the agent rejects the contract in additional markets. The monopolist may then optimally charge lower prices following rejection. The resulting consumer surplus may make rejection attractive to the agent in precisely those markets, thereby sustaining an alternative equilibrium.

Our construction must therefore do more than make acceptance optimal under a particular continuation pricing policy. It must ensure that no other continuation pricing policy can arise in equilibrium.

\shead{Constructing the contract}

We begin by distinguishing markets according to the difference between expected consumer valuation and monopoly profit. For any \(d>0\), let

\[
\mathcal F_d:=
\left\{
F\in\mathcal F:
\int v\,dF(v)-\pi_F^*\geq d
\right\}.
\]

Notice that for every \(F\notin\mathcal F_d\), we have \(W_F-\pi_F^*<d\). Thus, in these markets, charging a fee close to the informed monopoly profit is sufficient to extract almost the entire joint payoff.

Our construction also introduces two auxiliary markets. The first is \(F^r=(1-r)\delta_{\underline v}+r\delta_1\), in which most consumers have the lowest possible valuation and a small fraction have valuation one. The second is \(\delta_s\), in which all consumers have valuation \(s\in(\underline v,1)\). We choose \(r\) sufficiently small that \(\pi_{F^r}^*=\underline v\) and \(F^r\notin\mathcal F_d\). The choice of \(s\) will become clear below.

Table~\ref{tab:acceptance-payoffs} describes the acceptance payoff \(U_F\) that our contract delivers in each market.

\begin{table}[H]
\centering
\begingroup
\renewcommand{\arraystretch}{1.3}
\begin{tabular}{@{}p{0.36\linewidth}p{0.59\linewidth}@{}}
\hline
Market & Agent's acceptance payoff \(U_F\) \\
\hline
\(\delta_1\) & \(-1\) \\
\(\delta_t,\ t\notin\{s,1\}\) & \(et\) \\
\(\delta_s\) & \(u_s\) \\
\(F^r\) & \(r\delta_0/4\) \\
\(F\in\mathcal F_d\) & \([\delta_0-\omega,\delta_0]\) \\
All remaining markets & \([W_F-\pi_F^*+\varepsilon-\omega,\ W_F-\pi_F^*+\varepsilon]\) \\
\hline
\end{tabular}
\endgroup
\caption{The agent's acceptance payoff across markets.}
\label{tab:acceptance-payoffs}
\end{table}

Here, \(d,\varepsilon,\delta_0,e,\omega\) are small positive constants, and \(u_s\in(0,es)\). The intervals in the last two rows reflect the fact that the monopolist need only approximate the desired fee in these markets.

The acceptance-payoff schedule serves several purposes. First, the agent in market \(\delta_1\) always rejects the contract, since accepting gives him a negative payoff. Second, in ordinary point-mass markets, the agent's acceptance payoff is proportional to consumer valuation. This will allow us to characterize participation decisions in these markets by a cutoff. Third, in markets outside \(\mathcal F_d\), other than the point-mass markets and \(F^r\), the monopolist leaves the agent with slightly more than the difference between joint payoff and informed monopoly profit. Finally, the two auxiliary markets receive specially designed acceptance payoffs that will allow us to rule out alternative refusal equilibria.

As is well understood in the literature on costly verification, truthful reporting can be induced at arbitrarily small cost by verifying reports with low probability and imposing sufficiently severe penalties for misreporting.\footnote{See \citet*[Section~VI]{bdl} and \citet[Section~VI]{hy}.} In our setting, however, verification reveals demand at individual prices rather than the agent's entire private information. A separate argument is therefore needed to establish incentives for valid demand predictions.

The implementation described above, together with appropriate penalties for incorrect predictions, allows the monopolist to deliver the acceptance-payoff schedule in Table~\ref{tab:acceptance-payoffs} while obtaining a payoff of at least \(W_F-U_F-\tau\) whenever the agent accepts, where \(\tau>0\) can be made arbitrarily small. The formal construction is provided in the appendix.

Notice that the agent's acceptance payoff is strictly positive in every market other than \(\delta_1\) and is bounded above by \(d+\varepsilon\).

Consequently, there exists an equilibrium in which the agent rejects the contract if and only if \(F=\delta_1\). Following rejection, the monopolist charges price one. Since rejection then generates zero consumer surplus in every market, the agent's participation decisions are optimal.

In this equilibrium, the monopolist obtains \(W_{\delta_1}=1\) in market \(\delta_1\) and at least \(W_F-d-\varepsilon-\tau\) in every other market. Since \(W_F\geq\underline v>0\), the monopolist can guarantee a fraction \(\alpha\) of the joint payoff in every market in this equilibrium by choosing \(d,\varepsilon,\tau\) sufficiently small.

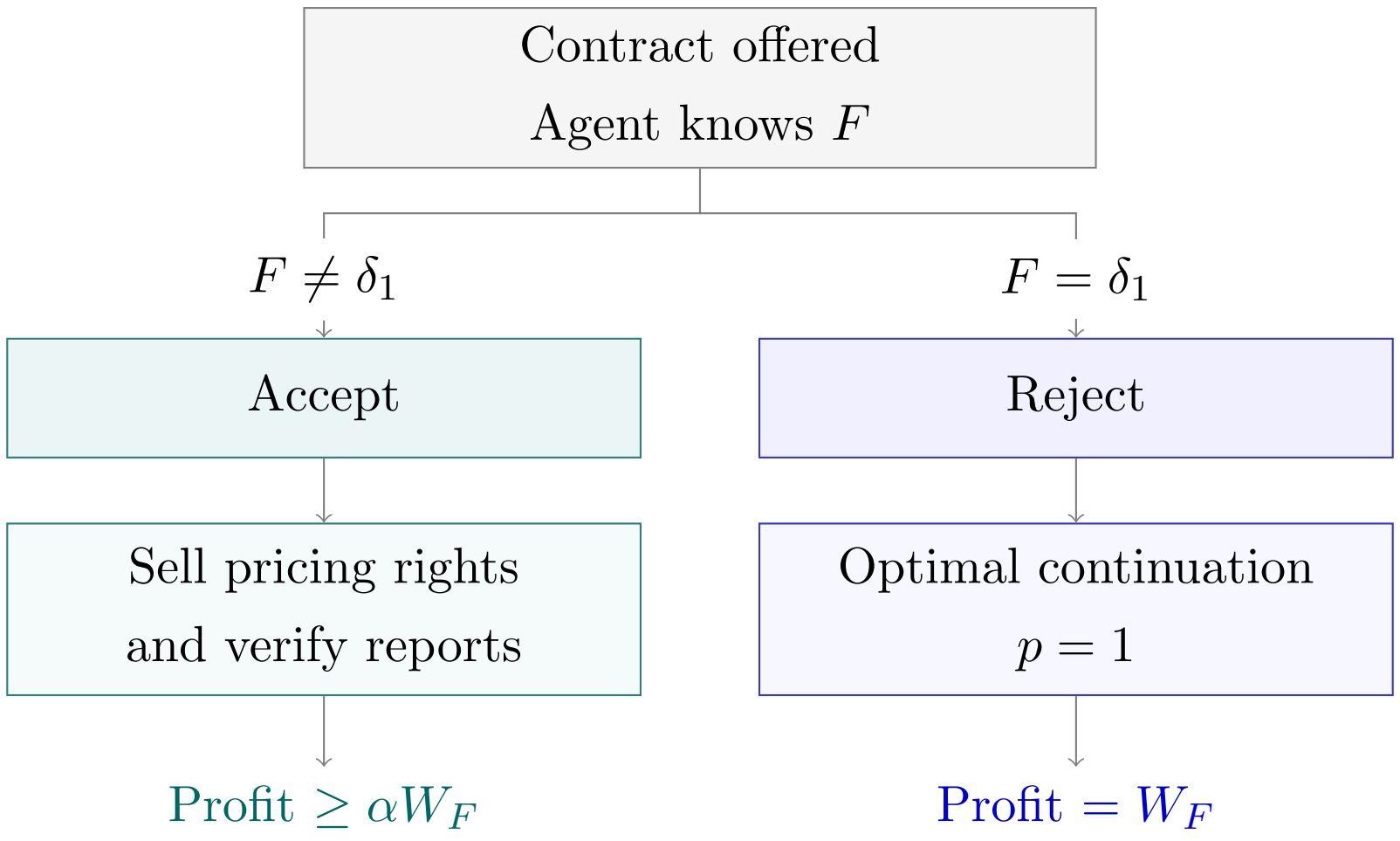
\begin{figure}[H]
\centering
\begin{tikzpicture}[x=1cm,y=1cm,every node/.style={font=\small},
 topbox/.style={draw=gray,fill=gray!8,align=center,minimum width=6cm,minimum height=1.1cm},
 acceptbox/.style={draw=teal!65!gray,fill=teal!8,align=center,minimum width=4.8cm,minimum height=.9cm},
 rejectbox/.style={draw=blue!55!gray,fill=blue!6,align=center,minimum width=4.8cm,minimum height=.9cm}]
 \node[topbox] (offer) at (0,0) {Contract offered\\Agent knows $F$};
 \node[acceptbox] (accept) at (-2.85,-2.35) {Accept};
 \node[rejectbox] (reject) at (2.85,-2.35) {Reject};
 \node[acceptbox,minimum height=1.3cm,fill=teal!4] (rights) at (-2.85,-3.95) {Sell pricing rights\\and verify reports};
 \node[rejectbox,minimum height=1.3cm,fill=blue!3] (pricing) at (2.85,-3.95) {Optimal continuation\\$p=1$};
 \node[text=teal!80!black] (acceptprofit) at (-2.85,-5.45) {Profit $\geq\alpha W_F$};
 \node[text=blue!80!black] (rejectprofit) at (2.85,-5.45) {Profit $=W_F$};
 \draw[->,gray] (offer.south) -- (0,-.95) -- (-2.85,-.95) -- (accept.north);
 \draw[->,gray] (0,-.95) -- (2.85,-.95) -- (reject.north);
 \node[fill=white] at (-2.85,-1.45) {$F\neq\delta_1$};
 \node[fill=white] at (2.85,-1.45) {$F=\delta_1$};
 \draw[->,gray] (accept.south) -- (rights.north);
 \draw[->,gray] (reject.south) -- (pricing.north);
 \draw[->,gray] (rights.south) -- (acceptprofit.north);
 \draw[->,gray] (pricing.south) -- (rejectprofit.north);
\end{tikzpicture}
\caption{The intended equilibrium of the contract.}
\label{fig:intended}
\end{figure}

If we were interested only in the best equilibrium, the proof would end here. The main difficulty is to show that the contract admits no alternative refusal equilibrium.

\shead{Ruling out alternative refusal equilibria}

\textbf{The role of the first auxiliary market.} Consider an arbitrary equilibrium with continuation pricing policy \(G\). The first useful property of market \(F^r\) is that its consumer surplus is at least a fraction \(r\) of consumer surplus in any other market. In particular,

\[
CS_{F^r}(G)
=rCS_{\delta_1}(G)
\geq rCS_F(G)
\qquad\text{for every }F\in\mathcal F.
\]

Since the acceptance payoff of the agent in market \(F^r\) is only \(r\delta_0/4\), acceptance by this agent implies that \(\lambda CS_{\delta_1}(G)\leq\delta_0/4\). Consequently, the agent's refusal payoff in every market is at most \(\delta_0/4\).

By construction, the acceptance payoff in every other market with heterogeneous consumer valuations exceeds this bound. Thus, if the agent in market \(F^r\) accepts, so do all agents in markets with heterogeneous valuations.

It is therefore particularly valuable for the monopolist to induce acceptance in market \(F^r\). The challenge is to ensure that the agent in this market accepts in every equilibrium.

To understand how we achieve this, consider the implications of rejection by \(F^r\). Since monopoly profit in this market is attained by charging the lowest possible price, the monopolist must assign substantial probability to price \(\underline v\) in order to secure a sufficiently high fraction of monopoly profit following rejection. In fact, as we establish in the appendix, \(G(\{\underline v\})>\beta(\underline v)/2\) whenever \(F^r\) belongs to the refusal set.

Now consider participation in ordinary point-mass markets. The agent in market \(\delta_t\) obtains \(et\) from acceptance and \(\lambda CS_{\delta_t}(G)\) from rejection. Hence, he prefers rejection if and only if

\[
\frac{\lambda CS_{\delta_t}(G)}{t}
=
\lambda\int\left(1-\frac pt\right)^+dG(p)>e.
\]

Because the monopolist assigns positive probability to price \(\underline v\), the left-hand side is strictly increasing in \(t\). Consequently, there exists a cutoff \(h\) such that all ordinary point-mass markets below \(h\) accept, whereas all those above \(h\) reject. Moreover, since the monopolist charges price \(\underline v\) with substantial probability, the cutoff is close to \(\underline v\) when \(e\) is small.

This observation considerably simplifies the monopolist's continuation pricing problem. Conditional on rejection by \(F^r\), the optimal pricing policy is determined entirely by three groups of markets: \(F^r\), the point-mass markets above \(h\), and, possibly, the auxiliary market \(\delta_s\).

The other markets do not affect the optimal pricing policy, for two reasons. First, markets belonging to \(\mathcal F_d\) have sufficiently high expected consumer valuation relative to monopoly profit that the pricing policy obtained from the simpler problem already guarantees the required fraction of monopoly profit in these markets. Second, among the remaining markets with heterogeneous valuations, only those with an optimal monopoly price above \(h\) can reject. The same pricing policy also guarantees the required fraction of monopoly profit in these markets.

This reduction allows us to characterize the monopolist's continuation pricing policy explicitly, depending on whether the agent in the second auxiliary market accepts or rejects.

\textbf{The role of the second auxiliary market.} We now show how the monopolist can exploit the effect of an agent's participation decision on his own refusal payoff to rule out rejection by \(F^r\).

Suppose first that the agent in market \(\delta_s\) accepts. The monopolist then faces a continuation pricing problem involving \(F^r\) and the point-mass markets above \(h\). The optimal pricing policy assigns positive probability to prices \(\underline v\) and \(h\), and randomizes continuously over prices above \(h\).

Let \(h_0\) denote the participation cutoff induced by this pricing policy. We choose \(s\) strictly between \(\underline v\) and \(h_0\).

Now suppose that the agent in market \(\delta_s\) rejects. The monopolist must additionally guarantee a sufficiently high fraction of monopoly profit in market \(\delta_s\). This changes the optimal continuation pricing policy: the monopolist now assigns positive probability to price \(s\), in addition to prices \(\underline v\) and \(h\), while continuing to randomize over prices above \(h\).

The inclusion of \(\delta_s\) in the refusal set has two effects. Holding the cutoff \(h\) fixed, it lowers the fraction of monopoly profit that the monopolist can guarantee and increases the consumer surplus generated in market \(\delta_h\). The latter effect, in turn, makes rejection more attractive to ordinary point-mass markets, thereby lowering the participation cutoff.

Let \(h_1\) denote the cutoff when the agent in market \(\delta_s\) rejects. As we establish in the appendix, \(s<h_1<h_0\).

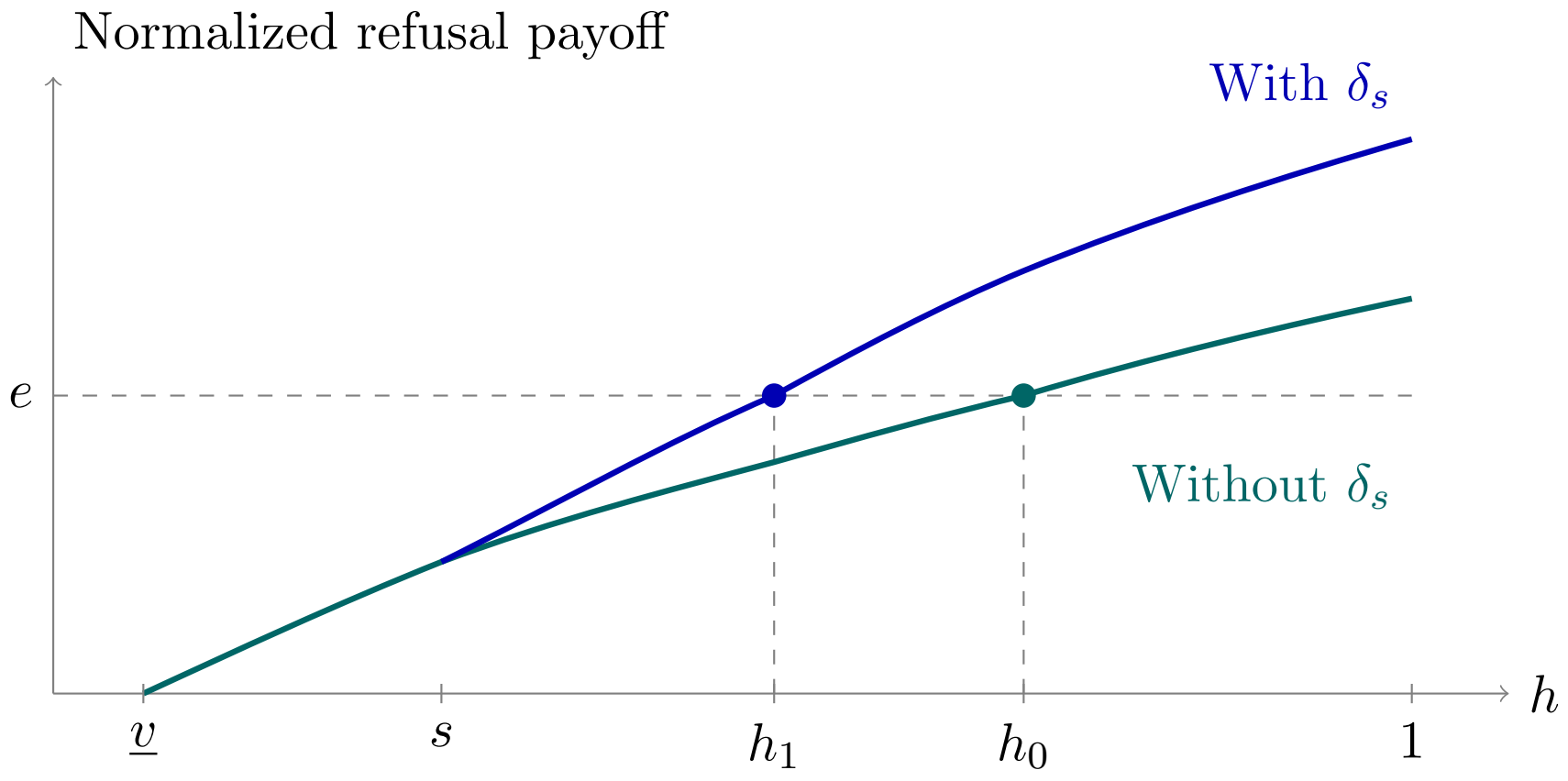
\begin{figure}[H]
\centering
\begin{tikzpicture}[x=1cm,y=1cm,every node/.style={font=\small}]
 \draw[->,gray] (0,0) -- (10.5,0) node[right,black] {$h$};
 \draw[->,gray] (0,0) -- (0,4.45);
 \node[anchor=west] at (0,4.75) {Normalized refusal payoff};
 \draw[dashed,gray] (0,2.15) -- (9.8,2.15);
 \node[left] at (0,2.15) {$e$};
 \draw[dashed,gray] (5.2,0) -- (5.2,2.15);
 \draw[dashed,gray] (7,0) -- (7,2.15);
 % The two curves share the point (s, payoff) = (2.8,.95).
 % Each segment has increasing x and y control points.
 \draw[very thick,teal!80!black] (.65,0)
  .. controls (1.3,.3) and (2.05,.65) .. (2.8,.95)
  .. controls (3.6,1.25) and (4.45,1.47) .. (5.2,1.67)
  .. controls (5.8,1.84) and (6.4,2.01) .. (7,2.15)
  .. controls (7.9,2.42) and (8.9,2.66) .. (9.8,2.85);
 \draw[very thick,blue!70!black] (2.8,.95)
  .. controls (3.6,1.35) and (4.45,1.83) .. (5.2,2.15)
  .. controls (5.8,2.48) and (6.4,2.8) .. (7,3.05)
  .. controls (7.9,3.42) and (8.9,3.74) .. (9.8,4.0);
 \fill[blue!70!black] (5.2,2.15) circle (2.5pt);
 \fill[teal!80!black] (7,2.15) circle (2.5pt);
 \node[anchor=south east,text=blue!70!black] at (9.8,4.08) {With $\delta_s$};
 \node[anchor=north east,text=teal!80!black] at (9.8,1.8) {Without $\delta_s$};
 \foreach \x in {.65,2.8,5.2,7,9.8} {\draw[gray] (\x,.07) -- (\x,-.07);}
 \node[below] at (.65,-.07) {$\underline v$};
 \node[below] at (2.8,-.07) {$s$};
 \node[below] at (5.2,-.07) {$h_1$};
 \node[below] at (7,-.07) {$h_0$};
 \node[below] at (9.8,-.07) {$1$};
\end{tikzpicture}
\caption{The effect of rejection by the agent in market \(\delta_s\) on the participation cutoff.}
\label{fig:auxiliary-participation-cutoff}
\end{figure}

To see how these changes affect the agent in market \(\delta_s\), let \(\gamma_0\) and \(\gamma_1\) denote the fractions of informed monopoly profit that the monopolist guarantees under the two continuation pricing policies, evaluated at their respective participation cutoffs.

A useful property of the optimal pricing policies is that

\[
\gamma_i=\left(1-\frac e\lambda\right)\beta(h_i),
\qquad i\in\{0,1\}.
\]

Since \(\beta\) is strictly increasing and \(h_1<h_0\), we have \(\gamma_1<\gamma_0\). Moreover, under either pricing policy, the probability assigned to price \(\underline v\) is proportional to the fraction of monopoly profit that the monopolist guarantees, with the same factor of proportionality.

Since \(\underline v\) is the only price strictly below \(s\) charged under either pricing policy, it follows that consumer surplus in market \(\delta_s\) is strictly lower when the agent in this market rejects than when he accepts.

This is the key property of the second auxiliary market: \textbf{including this market in the refusal set changes the monopolist's optimal continuation pricing policy in a way that reduces the agent's own refusal payoff.}

We exploit this property by choosing the acceptance payoff \(u_s\) strictly between these two refusal payoffs.

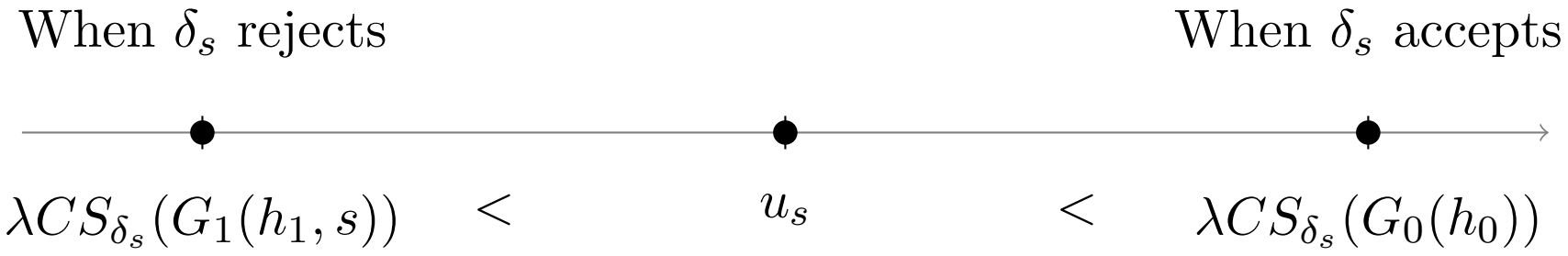
\begin{figure}[H]
\centering
\begin{tikzpicture}[x=1cm,y=1cm,every node/.style={font=\small}]
 \draw[->,gray] (-.5,0) -- (10.5,0);
 \foreach \x in {.8,5,9.2} {
  \draw[black] (\x,-.12) -- (\x,.12);
  \fill[black] (\x,0) circle (2.5pt);
 }
 \node[above,align=center] at (.8,.4) {When $\delta_s$ rejects};
 \node[above,align=center] at (9.2,.4) {When $\delta_s$ accepts};
 \node[below] at (.8,-.3) {$\lambda CS_{\delta_s}(G_1(h_1,s))$};
 \node[below] at (5,-.3) {$u_s$};
 \node[below] at (9.2,-.3) {$\lambda CS_{\delta_s}(G_0(h_0))$};
 \node[below] at (2.9,-.3) {$<$};
 \node[below] at (7.1,-.3) {$<$};
\end{tikzpicture}
\caption{The choice of the acceptance payoff in the second auxiliary market. The diagram is schematic; the distances between the three points have no quantitative significance.}
\label{fig:auxiliary-refusal-payoffs}
\end{figure}

Suppose, toward a contradiction, that the agent in market \(F^r\) rejects in some equilibrium. If the agent in market \(\delta_s\) accepts, his refusal payoff exceeds his acceptance payoff, and hence he strictly prefers to reject. If, instead, the agent in market \(\delta_s\) rejects, his refusal payoff falls below his acceptance payoff, and hence he strictly prefers to accept.

Neither possibility is consistent with equilibrium. Therefore, the agent in market \(F^r\) accepts in every equilibrium.

\textbf{The remaining markets.} Once we have established acceptance by the agent in market \(F^r\), the remaining participation problems are relatively straightforward.

As explained above, acceptance by this agent places a tight upper bound on the refusal payoff in every market. This ensures acceptance by all other agents in markets with heterogeneous consumer valuations. The choice of \(u_s\) also ensures acceptance by the agent in market \(\delta_s\).

It remains to consider ordinary point-mass markets. Suppose the agent rejects in some of these markets. Since his refusal payoff relative to valuation is increasing in valuation, there must again exist a participation cutoff \(h\) such that ordinary point-mass markets above \(h\) reject and those below \(h\) accept.

The monopolist then faces a robust pricing problem involving only point-mass markets above \(h\). The optimal continuation pricing policy is \(G_h\), which assigns probability one to prices weakly above \(h\). But under this pricing policy, the agent in market \(\delta_h\) obtains no consumer surplus from rejection, whereas his acceptance payoff is strictly positive. This contradicts the participation condition that defines the cutoff \(h\).

Hence, the agent accepts in every market other than \(\delta_1\), and the monopolist charges price one following rejection. Thus, the agent's participation decision in every market and the monopolist's pricing policy following rejection are the same in every equilibrium.

\shead{Discussion}

The construction illustrates the importance of distinguishing the agent's reporting incentives after accepting the contract from his participation incentives before accepting it.

To address the participation problem, the monopolist deliberately introduces discontinuities into the agent's acceptance-payoff schedule across markets. These discontinuities, however, create additional reporting incentives: a small misrepresentation of demand may allow the agent to pay a substantially lower fee, even when the probability of detecting the misrepresentation is small.

Our verification procedure addresses this difficulty by allowing the agent to qualify for different fees through finite, verifiable predictions about demand. The monopolist can thus exploit the agent's distributional knowledge without requiring full disclosure of the valuation distribution in ordinary markets with heterogeneous consumer valuations.

The complete construction and proof are provided in Appendix~\ref{app:theorem-1}.

\section{Conclusion}\label{sec:conclusion}

This paper studies how an uninformed monopolist can benefit from contracting with an agent who knows demand and cares about consumer surplus. The agent's concern for consumers is both a source of conflict and a source of additional profit. We show that the monopolist can exploit the latter while overcoming the former, obtaining almost as much as if the agent revealed demand for free and paid the monopolist his full valuation of the resulting consumer surplus, in every market and every equilibrium.

The agent obtains almost no payoff despite knowing demand perfectly while the monopolist knows only the support of valuations. Indeed, the agent would be strictly better off in many markets if he were to reject the contract in every market, leaving the monopolist uninformed. Yet such behavior cannot be sustained in equilibrium. By carefully designing the agent's acceptance payoffs across markets, the monopolist ensures that, in every equilibrium, the agent rejects only when all consumers have the highest possible valuation. Our construction thus rules out alternative equilibria in which widespread rejection induces low prices and, in turn, makes rejection attractive.

Our analysis has several implications. First, the more the agent cares about consumers, the more surplus the monopolist can extract. As his weight on consumer surplus approaches that on monetary transfers, the monopolist can come arbitrarily close to extracting the entire gains from trade in every market. Second, the monopolist may prefer to remain uninformed even if she could learn demand for free. By learning demand before contracting, she loses her ability to exploit the informational content of the agent's rejection and may have to leave him a substantial rent.

\clearpage
\appendix
\section{Proof of the Second Part of Theorem~\ref{thm:value}}\label{app:theorem-1}

We use the construction and acceptance-payoff schedule in Section~\ref{sec:value} and Table~\ref{tab:acceptance-payoffs}.

\subsection{Preliminary Results}\label{app:preliminary-results}

Recall the definition of $\beta$ in Section~\ref{sec:value}. For any $x\in[\underline v,1]$, let $G_x$ denote the pricing policy that places probability $\beta(x)$ on price $x$ and has density $\beta(x)/p$ over $(x,1)$. In particular, $G_1=\delta_1$.

Adapting the argument of \citet[Theorem~2.1]{hr}, we establish the following result.

\begin{lemma}\label{lem:robust-pricing}
For any $x\in[\underline v,1]$:

\begin{enumerate}
\renewcommand{\labelenumi}{(\roman{enumi})}
\item Under $G_x$, the monopolist's expected profit is
\[
\pi_F(G_x)=\beta(x)\int_{[x,1]}v\,dF(v).
\]
In particular, if \(\int_{[x,1]}v\,dF(v)\geq\pi_F^*\), then
\[
\pi_F(G_x)\geq\beta(x)\pi_F^*.
\]

\item Suppose that $G_x$ guarantees a fraction $\beta(x)$ of informed monopoly profit over a set of markets $\mathcal R$. If $\mathcal R$ contains every point-mass distribution $\delta_t$ with $t\in(x,1]$, then $G_x$ is the unique optimal robust pricing policy over $\mathcal R$, with guarantee $\beta(x)$. For $x=1$, the same conclusion holds provided $\delta_1\in\mathcal R$.

\end{enumerate}
\end{lemma}

\begin{proof}
To establish part (i), observe that
\[
\begin{aligned}
\pi_F(G_x)&=x\beta(x)D_F(x)+\int_x^1pD_F(p)\frac{\beta(x)}p\,dp\\
&=\beta(x)\left[xD_F(x)+\int_x^1D_F(p)\,dp\right]\\
&=\beta(x)[xD_F(x)+CS_F(x)]\\
&=\beta(x)\int_{[x,1]}v\,dF(v),
\end{aligned}
\]
where the last equality follows from
\[
\begin{aligned}
xD_F(x)+CS_F(x)&=\int_{[x,1]}x\,dF(v)+\int_{[x,1]}(v-x)\,dF(v)\\
&=\int_{[x,1]}v\,dF(v).
\end{aligned}
\]
The desired guarantee follows immediately.

To establish part (ii), suppose first that $x<1$. Consider any pricing policy $G$ that guarantees a fraction $\gamma$ of informed monopoly profit over $\mathcal R$.

Since $\delta_t\in\mathcal R$ for every $t\in(x,1]$, and the informed monopoly profit in market $\delta_t$ equals $t$, we have
\[
H(t):=\int_{[\underline v,t]}p\,dG(p)\geq\gamma t\qquad\text{for every }t\in(x,1].
\]
By right continuity of $H$, the inequality also holds at $t=x$.

Changing the order of integration yields
\[
\begin{aligned}
\int_x^1\frac{H(t)}{t^2}\,dt&=\int_x^1\int_{[\underline v,t]}\frac{p}{t^2}\,dG(p)\,dt\\
&=\int_{[\underline v,1]}p\left[\int_{\max\{x,p\}}^1\frac{1}{t^2}\,dt\right]dG(p)\\
&=\int_{[\underline v,1]}\left[\frac{p}{\max\{x,p\}}-p\right]dG(p).
\end{aligned}
\]
Since \(H(1)=\int_{[\underline v,1]}p\,dG(p)\), it follows that
\begin{equation}\label{eq:robust-pricing-bound}
\begin{aligned}
1&\geq\int\min\left\{1,\frac px\right\}dG(p)\\
&=H(1)+\int_x^1\frac{H(t)}{t^2}\,dt\\
&\geq\gamma+\int_x^1\frac{\gamma}{t}\,dt\\
&=\gamma[1+\log(1/x)],
\end{aligned}
\end{equation}
where the first inequality follows because $G$ is a probability distribution and the last follows from $H(t)\geq\gamma t$.

Hence,
\[
\gamma\leq\frac{1}{1+\log(1/x)}=\beta(x).
\]
Since $G_x$ guarantees $\beta(x)$ over $\mathcal R$, it is optimal.

Finally, if $G$ guarantees $\beta(x)$, both inequalities in (\ref{eq:robust-pricing-bound}) must hold with equality. The first requires $G$ to assign zero probability to prices strictly below $x$. The second requires \(H(1)=\beta(x)\) and \(H(t)=\beta(x)t\qquad\text{for almost every }t\in[x,1]\). By right continuity of $H$, the latter equality extends to every $t\in[x,1)$. Together, these conditions imply that $G$ places probability $\beta(x)$ on price $x$, has density $\beta(x)/p$ over $(x,1)$, and assigns no probability to price one. Thus, $G=G_x$, establishing uniqueness.

If $x=1$, any pricing policy that guarantees $\beta(1)=1$ must obtain profit one in market $\delta_1$. This requires charging one with probability one. Hence, $G_1=\delta_1$ is uniquely optimal.
\end{proof}

\subsection{Implementing the Acceptance-Payoff Schedule}\label{app:constructing-contract}

\begin{proof}[Proof of the second part of Theorem~\ref{thm:value}]

Use the definitions in Section~\ref{sec:value} and the acceptance-payoff schedule in Table~\ref{tab:acceptance-payoffs}. Let $U_F$ denote the maximum payoff the agent can obtain by accepting the contract and reporting optimally.

Fix small positive parameters $d,\varepsilon,\delta_0$, with $\delta_0<\varepsilon/2$. Choose $r>0$ sufficiently small that $r<\underline v$ and $r(1-\underline v)<d$, so that \(\pi_{F^r}^*=\underline v,\qquad F^r\notin\mathcal F_d\). The auxiliary point-mass market has $s\in(\underline v,1)$ and $u_s\in(0,es)$. We specify $s$ and $u_s$ in Appendix~\ref{app:alternative-refusal-equilibria}.

We choose $e$ sufficiently small relative to $\delta_0,\varepsilon$, and $d$, and choose $\omega<\delta_0/2$. We provide the precise restrictions on these parameters in Appendix~\ref{app:alternative-refusal-equilibria}.

\begin{lemma}\label{lem:contract-implementation}
For the acceptance payoffs specified in Table~\ref{tab:acceptance-payoffs} and any $\tau>0$, there exists a contract such that:

\begin{enumerate}
\renewcommand{\labelenumi}{(\roman{enumi})}
\item The agent's maximum payoff from accepting satisfies the specified acceptance payoffs in every market.

\item Whenever an agent other than the one in market $\delta_1$ accepts, the monopolist obtains expected net profit of at least
\[W_F-U_F-\tau.\]
\end{enumerate}
\end{lemma}

We prove Lemma~\ref{lem:contract-implementation} in Appendix~\ref{app:proof-contract-implementation}.

\subsection{Ruling Out Alternative Refusal Equilibria}\label{app:alternative-refusal-equilibria}

Fix an arbitrary equilibrium of our contract, with refusal set $\mathcal R$ and continuation pricing policy $G$. Since the agent's acceptance payoff in market $\delta_1$ is negative, whereas his refusal payoff is nonnegative, we have $\delta_1\in\mathcal R$.

We proceed in three steps. First, we show that rejection by the auxiliary market $F^r$ severely restricts the continuation pricing policy and the set of other refusing markets. Second, we show that neither acceptance nor rejection by the auxiliary market $\delta_s$ is consistent with rejection by $F^r$. Finally, once $F^r$ accepts, we establish that every agent other than the one in market $\delta_1$ strictly prefers to accept.

\shead{Step 1. Restricting the refusal set when $F^r$ rejects}

Recall that
\[F^r=(1-r)\delta_{\underline v}+r\delta_1.\]

Specifically, writing \(CS_F(G):=\int CS_F(p)\,dG(p)\), we have
\[CS_{F^r}(G)=rCS_{\delta_1}(G)\geq rCS_F(G)\qquad\text{for every }F\in\mathcal F.\]

Suppose that an agent in a market $F\in\mathcal F_d$ rejects. By his participation condition,
\[\lambda CS_F(G)\geq U_F\geq\delta_0-\omega>\frac{\delta_0}{2}.\]

It follows that
\[\begin{aligned}\lambda CS_{F^r}(G)&\geq r\lambda CS_F(G)\\&>\frac{r\delta_0}{2}\\&>U_{F^r},\end{aligned}\]
where the last inequality follows from $U_{F^r}=r\delta_0/4$.

\textbf{Thus, if any agent in a market belonging to $\mathcal F_d$ rejects, the agent in market $F^r$ strictly prefers to reject as well.}

We now derive the implications of rejection by $F^r$.

\shead{Continuation pricing} Suppose that $F^r\in\mathcal R$. Since $G_{\underline v}$ guarantees a fraction $\beta(\underline v)$ of informed monopoly profit over the entire class $\mathcal F$, sequential optimality requires
\[\pi_F(G)\geq\beta(\underline v)\pi_F^*\qquad\text{for every }F\in\mathcal R.\]

In particular, since $\pi_{F^r}^*=\underline v$, \(\pi_{F^r}(G)\geq\beta(\underline v)\underline v\).

By construction of $F^r$, charging $\underline v$ generates sales to all consumers, whereas charging any higher price generates sales only to the fraction $r$ of consumers with valuation one. Hence,
\[\begin{aligned}\pi_{F^r}(G)&=\underline v(1-r)G(\{\underline v\})+r\int p\,dG(p)\\&\leq\underline v(1-r)G(\{\underline v\})+r.\end{aligned}\]

Combining these inequalities yields
\[G(\{\underline v\})\geq\frac{\beta(\underline v)-r/\underline v}{1-r}.\]

We choose $r$ sufficiently small that \(\frac r{\underline v}<\frac{\beta(\underline v)}2\).

Consequently,
\begin{equation}\label{eq:refusal-lowest-price-mass}
G(\{\underline v\})>\frac{\beta(\underline v)}2.
\end{equation}

\shead{Participation in point-mass markets} For any $t\in[\underline v,1]$, the agent in market $\delta_t$ obtains utility \(\lambda CS_{\delta_t}(G)=\lambda\int(t-p)^+\,dG(p)\) from rejecting the contract.

Recall that, except for the two markets $\delta_s$ and $\delta_1$, the agent's acceptance payoff in market $\delta_t$ is $et$. Thus, he strictly prefers rejection if and only if \(\frac{\lambda CS_{\delta_t}(G)}t>e\).

Notice that \(\frac{CS_{\delta_t}(G)}t=\int\left(1-\frac pt\right)^+dG(p)\) is continuous in $t$. Moreover, since $G$ assigns positive probability to $\underline v$, it is strictly increasing over $(\underline v,1]$.

At $t=\underline v$, this expression equals zero. At $t=1$, by (\ref{eq:refusal-lowest-price-mass}),
\[\lambda CS_{\delta_1}(G)>\frac{\lambda\beta(\underline v)}2(1-\underline v).\]

Therefore, for $e$ sufficiently small, there exists a unique $h\in(\underline v,1)$ satisfying
\begin{equation}\label{eq:refusal-point-mass-cutoff}
\lambda CS_{\delta_h}(G)=eh.
\end{equation}

Except for the two markets $\delta_s$ and $\delta_1$, the agent strictly prefers to accept if $t<h$ and strictly prefers to reject if $t>h$. The agent in market $\delta_h$ may be indifferent.

Furthermore, by (\ref{eq:refusal-lowest-price-mass}),
\[CS_{\delta_h}(G)\geq(h-\underline v)G(\{\underline v\})\geq\frac{\beta(\underline v)}2(h-\underline v).\]

Using (\ref{eq:refusal-point-mass-cutoff}), we obtain \(eh\geq\frac{\lambda\beta(\underline v)}2(h-\underline v)\).

Since $h\leq1$, it follows that
\begin{equation}\label{eq:refusal-cutoff-distance}
h-\underline v\leq\frac{2e}{\lambda\beta(\underline v)}.
\end{equation}

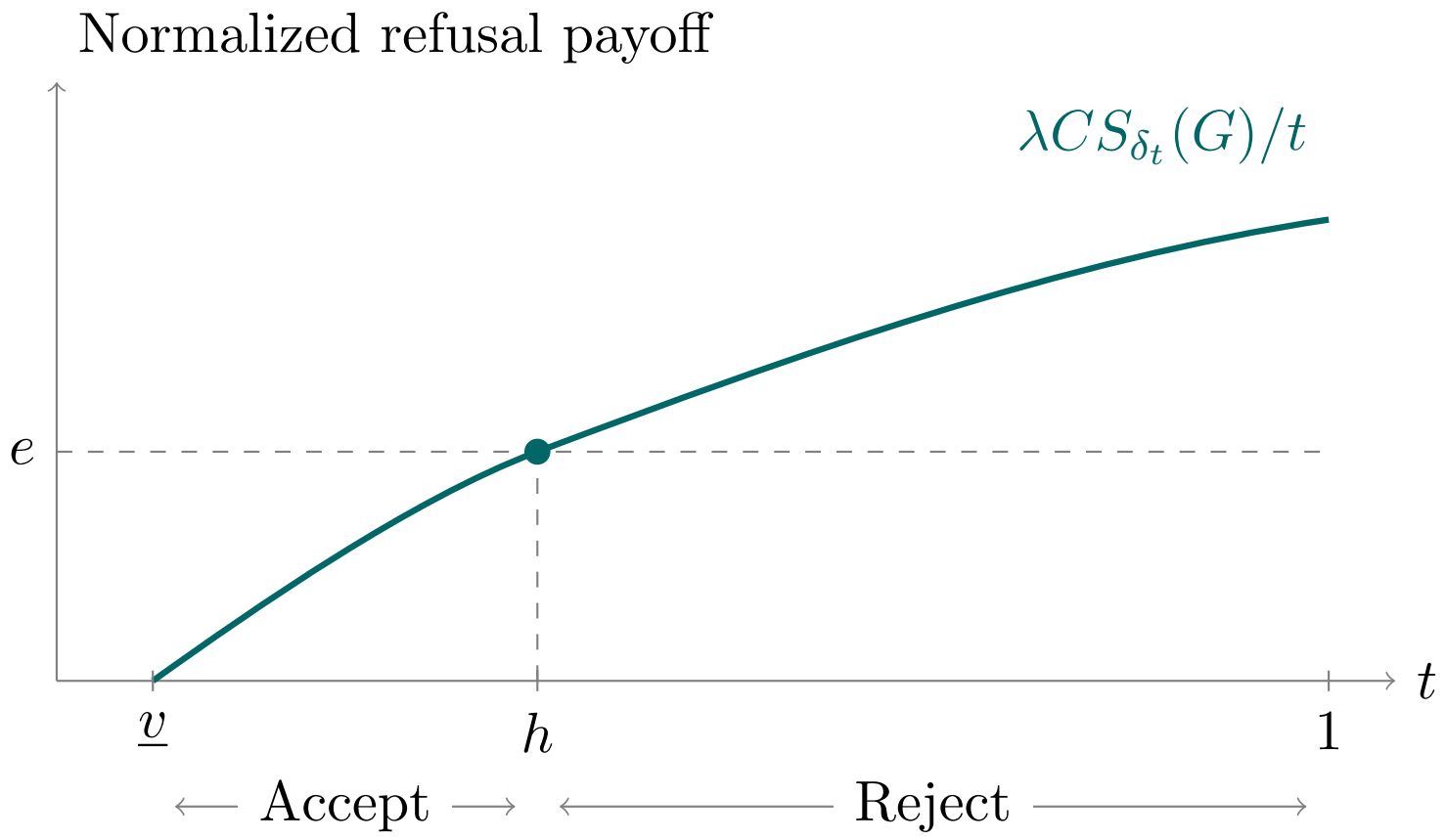
\begin{figure}[H]
\centering
\begin{tikzpicture}[x=1cm,y=1cm,every node/.style={font=\small}]
 \draw[->,gray] (0,0) -- (9.05,0) node[right,black] {$t$};
 \draw[->,gray] (0,0) -- (0,4.05);
 \node[anchor=west] at (0,4.35) {Normalized refusal payoff};
 \draw[dashed,gray] (0,1.55) -- (8.6,1.55);
 \node[left] at (0,1.55) {$e$};
 \draw[dashed,gray] (3.25,0) -- (3.25,1.55);
 \draw[very thick,teal!80!black] (.65,0)
  .. controls (1.35,.5) and (2.4,1.23) .. (3.25,1.55)
  .. controls (5,2.21) and (6.8,2.85) .. (8.6,3.12);
 \fill[teal!80!black] (3.25,1.55) circle (2.5pt);
 \node[anchor=south east,text=teal!80!black] at (8.6,3.35) {$\lambda CS_{\delta_t}(G)/t$};
 \foreach \x in {.65,3.25,8.6} {\draw[gray] (\x,.07) -- (\x,-.07);}
 \node[below] at (.65,-.07) {$\underline v$};
 \node[below] at (3.25,-.07) {$h$};
 \node[below] at (8.6,-.07) {$1$};
 \draw[<->,gray] (.8,-.85) -- (3.1,-.85)
  node[midway,fill=white,inner sep=4pt,text=black] {Accept};
 \draw[<->,gray] (3.4,-.85) -- (8.45,-.85)
  node[midway,fill=white,inner sep=4pt,text=black] {Reject};
\end{tikzpicture}
\caption{Participation in ordinary point-mass markets when $F^r$ rejects. As $e$ approaches zero, the cutoff $h$ approaches the lowest possible valuation. The figure excludes the auxiliary market $\delta_s$ and the market $\delta_1$.}
\label{fig:refusal-point-mass-cutoff}
\end{figure}

\shead{Participation in other markets} We next establish that, among the remaining markets outside $\mathcal F_d$, only those with an optimal monopoly price above $h$ can reject.

Consider a nonpoint market $F\notin\mathcal F_d$, other than $F^r$, and let $t^F$ denote its largest optimal monopoly price. Suppose that $t^F\leq h$.

Since the monopolist never charges a price below $\underline v$, the agent's refusal payoff satisfies \(\lambda CS_F(G)\leq\lambda CS_F(\underline v)\).

Moreover, by definition of $W_F$, \(W_F\geq\pi_F^*+\lambda CS_F(t^F)\).

Combining these inequalities, we obtain
\[\begin{aligned}\lambda CS_F(G)&\leq\lambda CS_F(t^F)+\lambda\int_{\underline v}^{t^F}D_F(p)\,dp\\&\leq W_F-\pi_F^*+\lambda(t^F-\underline v)\\&\leq W_F-\pi_F^*+\lambda(h-\underline v)\\&\leq W_F-\pi_F^*+\frac{2e}{\beta(\underline v)},\end{aligned}\]
where the last inequality follows from (\ref{eq:refusal-cutoff-distance}).

On the other hand, by construction, the agent's acceptance payoff satisfies \mbox{\(U_F\geq W_F-\pi_F^*+\varepsilon-\omega\)}.

Since $\omega<\delta_0/2<\varepsilon/4$, choosing $e$ sufficiently small that \(\frac{2e}{\beta(\underline v)}<\frac{\varepsilon}{2}\) ensures that \(\lambda CS_F(G)<U_F\).

Hence the agent strictly prefers to accept.

We conclude that, conditional on rejection by $F^r$, the refusal set consists of:

\begin{enumerate}
\item The auxiliary market $F^r$.
\item Every ordinary point-mass market $\delta_t$ with $t>h$, and possibly $\delta_h$.
\item Possibly the auxiliary point-mass market $\delta_s$.
\item Possibly markets in $\mathcal F_d$.
\item Possibly other nonpoint markets with an optimal monopoly price above $h$.
\end{enumerate}

The market $\delta_1$ necessarily rejects.

In the next step, we show that the last two groups do not affect the monopolist's optimal continuation pricing policy. Thus, the continuation pricing problem reduces to one involving only $F^r$, the point-mass markets above $h$, and possibly $\delta_s$.

\shead{Step 2. Ruling out rejection by $F^r$}

Suppose, toward a contradiction, that $F^r\in\mathcal R$.

We first solve two simpler robust pricing problems. The first involves $F^r$ and all point-mass markets $\delta_t$ with $t>h$. The second additionally includes the auxiliary market $\delta_s$, where $s<h$. We then show that the solutions to these problems also solve the monopolist's actual continuation pricing problem.

\shead{The pricing problem without $\delta_s$} Consider the set of markets
\[\mathcal R_0(h)=\{F^r\}\cup\{\delta_t:t\in(h,1]\}.\]
As in the proof of Lemma~\ref{lem:robust-pricing}, for any pricing policy $G$, define
\[H(t):=\int_{[\underline v,t]}p\,dG(p).\]
Let $\gamma$ denote the fraction of informed monopoly profit that $G$ guarantees over $\mathcal R_0(h)$.

Since every point-mass market $\delta_t$ with $t>h$ belongs to $\mathcal R_0(h)$, we have $H(t)\geq\gamma t$ for every $t>h$. By right continuity of $H$, the inequality also holds at $h$.

Moreover, since $\pi_{F^r}^*=\underline v$, the profit guarantee in market $F^r$ requires
\[\underline v(1-r)G(\{\underline v\})+rH(1)\geq\gamma\underline v.\]
Rearranging, we obtain
\begin{equation}\label{eq:auxiliary-lowest-price-mass}
G(\{\underline v\})\geq\frac{\gamma-(r/\underline v)H(1)}{1-r}.
\end{equation}
Recall the integration identity established in the proof of Lemma~\ref{lem:robust-pricing}. Evaluating it at $x=\underline v$ yields
\begin{equation}\label{eq:auxiliary-integration-identity}
1=H(1)+\int_{\underline v}^1\frac{H(t)}{t^2}\,dt.
\end{equation}
For every $t<h$, we have $H(t)\geq\underline vG(\{\underline v\})$, whereas for every $t\geq h$, we have $H(t)\geq\gamma t$. Substituting these inequalities into \eqref{eq:auxiliary-integration-identity} yields
\[\begin{aligned}1&=H(1)+\int_{\underline v}^{h}\frac{H(t)}{t^2}\,dt+\int_h^1\frac{H(t)}{t^2}\,dt\\&\geq H(1)+\underline vG(\{\underline v\})\int_{\underline v}^{h}\frac{1}{t^2}\,dt+\gamma\int_h^1\frac1t\,dt\\&=H(1)+G(\{\underline v\})\left(1-\frac{\underline v}{h}\right)+\gamma\log(1/h).\end{aligned}\]
Using \eqref{eq:auxiliary-lowest-price-mass}, we obtain
\[\begin{aligned}1&\geq H(1)+\frac{\gamma-(r/\underline v)H(1)}{1-r}\left(1-\frac{\underline v}{h}\right)+\gamma\log(1/h)\\&=H(1)\left[1-\frac{r}{\underline v(1-r)}\left(1-\frac{\underline v}{h}\right)\right]\\&\quad+\gamma\left[\frac{1}{1-r}\left(1-\frac{\underline v}{h}\right)+\log(1/h)\right].\end{aligned}\]
For $r$ sufficiently small, the coefficient of $H(1)$ is strictly positive. Since $H(1)\geq\gamma$, it follows that
\[1\geq\gamma\left[1+\log(1/h)+\frac{\underline v-r}{\underline v(1-r)}\left(1-\frac{\underline v}{h}\right)\right].\]
For convenience, define
\[\kappa:=\frac{\underline v-r}{\underline v(1-r)}.\]
We have thus established that no pricing policy can guarantee more than
\begin{equation}\label{eq:auxiliary-guarantee-without}
\gamma_0(h):=\frac{1}{1+\log(1/h)+\kappa(1-\underline v/h)}.
\end{equation}
This bound is attained by the pricing policy that places probability $\kappa\gamma_0(h)$ on price $\underline v$, probability $\gamma_0(h)\left(1-\frac{\underline v\kappa}{h}\right)$ on price $h$, and has density $\gamma_0(h)/p$ over $(h,1)$.

To verify this, observe that under this policy,
\[H(t)=\begin{cases}\underline v\kappa\gamma_0(h),&\underline v\leq t<h,\\\gamma_0(h)t,&h\leq t\leq1.\end{cases}\]
Thus, it guarantees exactly $\gamma_0(h)$ of informed monopoly profit in every point-mass market with $t\geq h$. In market $F^r$, it generates profit
\[\begin{aligned}\pi_{F^r}(G)&=\underline v(1-r)\kappa\gamma_0(h)+r\gamma_0(h)\\&=\underline v\gamma_0(h),\end{aligned}\]
where the last equality follows from the definition of $\kappa$.

Hence the pricing policy attains the upper bound in \eqref{eq:auxiliary-guarantee-without}.

Moreover, it is uniquely optimal. Attaining the upper bound requires every inequality in the preceding derivation to hold with equality. In particular, $H(1)=\gamma_0(h),\qquad G(\{\underline v\})=\kappa\gamma_0(h)$, and
\[H(t)=\begin{cases}\underline v\kappa\gamma_0(h),&\underline v\leq t<h,\\\gamma_0(h)t,&h\leq t<1,\end{cases}\]
almost everywhere. By right continuity of $H$, these conditions uniquely determine the pricing policy.

We denote this policy by $G_0(h)$.

\shead{The pricing problem with $\delta_s$} Now suppose that $s<h$, and consider the set of markets $\mathcal R_1(h,s)=\mathcal R_0(h)\cup\{\delta_s\}$. The additional market imposes the profit requirement $H(s)\geq\gamma s$. Thus, in addition to the requirements in the previous pricing problem, we have $H(t)\geq\gamma s$ for every $t\in[s,h)$.

Using the integration identity in \eqref{eq:auxiliary-integration-identity}, we obtain
\[\begin{aligned}1&=H(1)+\int_{\underline v}^s\frac{H(t)}{t^2}\,dt+\int_s^h\frac{H(t)}{t^2}\,dt+\int_h^1\frac{H(t)}{t^2}\,dt\\&\geq H(1)+\underline vG(\{\underline v\})\int_{\underline v}^s\frac{1}{t^2}\,dt\\&\quad+\gamma s\int_s^h\frac{1}{t^2}\,dt+\gamma\int_h^1\frac1t\,dt\\&=H(1)+G(\{\underline v\})\left(1-\frac{\underline v}{s}\right)+\gamma\left(1-\frac sh\right)+\gamma\log(1/h).\end{aligned}\]
Substituting \eqref{eq:auxiliary-lowest-price-mass} and using $H(1)\geq\gamma$, as in the previous pricing problem, yields
\[1\geq\gamma\left[2-\frac sh+\log(1/h)+\kappa\left(1-\frac{\underline v}{s}\right)\right].\]
Hence, no pricing policy can guarantee more than
\begin{equation}\label{eq:auxiliary-guarantee-with}
\gamma_1(h,s):=\frac{1}{2-s/h+\log(1/h)+\kappa(1-\underline v/s)}.
\end{equation}
This bound is attained by the pricing policy that places probability $\kappa\gamma_1(h,s)$ on price $\underline v$, probability $\gamma_1(h,s)\left(1-\frac{\underline v\kappa}{s}\right)$ on price $s$, probability $\gamma_1(h,s)\left(1-\frac sh\right)$ on price $h$, and has density $\gamma_1(h,s)/p$ over $(h,1)$.

Under this pricing policy,
\[H(t)=\begin{cases}\underline v\kappa\gamma_1(h,s),&\underline v\leq t<s,\\s\gamma_1(h,s),&s\leq t<h,\\t\gamma_1(h,s),&h\leq t\leq1.\end{cases}\]
Consequently, it guarantees exactly $\gamma_1(h,s)$ of informed monopoly profit in market $F^r$, in market $\delta_s$, and in every point-mass market with $t\geq h$.

The same equality argument as in the previous pricing problem establishes uniqueness. We denote this pricing policy by $G_1(h,s)$.

\begin{figure}[H]
\centering
\begin{tikzpicture}[x=1cm,y=1cm,every node/.style={font=\small}]
 \node[anchor=west] at (0,3.15) {Without $\delta_s$: $G_0(h)$};
 \draw[->,gray] (0,0) -- (10.4,0) node[right,black] {$p$};
 \fill[teal!12] (6.7,0) -- (6.7,1.1)
  .. controls (7.65,.99) and (8.8,.86) .. (9.8,.75) -- (9.8,0) -- cycle;
 \draw[thick,teal!80!black] (6.7,1.1)
  .. controls (7.65,.99) and (8.8,.86) .. (9.8,.75);
 \draw[very thick,teal!80!black] (.7,0) -- (.7,1.1);
 \draw[very thick,teal!80!black] (6.7,0) -- (6.7,2.1);
 \node[above] at (.7,1.15) {$\kappa\gamma_0$};
 \node[above] at (6.7,2.15) {$\gamma_0(1-\underline v\kappa/h)$};
 \node[text=teal!80!black] at (8.5,1.5) {$\gamma_0/p$};
 \foreach \x in {.7,6.7,9.8} {\draw[gray] (\x,.07) -- (\x,-.07);}
 \node[below] at (.7,-.07) {$\underline v$};
 \node[below] at (6.7,-.07) {$h$};
 \node[below] at (9.8,-.07) {$1$};
 \begin{scope}[yshift=-4cm]
  \node[anchor=west] at (0,3.15) {With $\delta_s$: $G_1(h,s)$};
  \draw[->,gray] (0,0) -- (10.4,0) node[right,black] {$p$};
  \fill[blue!9] (6.7,0) -- (6.7,1.1)
   .. controls (7.65,.99) and (8.8,.86) .. (9.8,.75) -- (9.8,0) -- cycle;
  \draw[thick,blue!70!black] (6.7,1.1)
   .. controls (7.65,.99) and (8.8,.86) .. (9.8,.75);
  \draw[very thick,blue!70!black] (.7,0) -- (.7,1.1);
  \draw[very thick,blue!70!black] (3.7,0) -- (3.7,1.4);
  \draw[very thick,blue!70!black] (6.7,0) -- (6.7,2.1);
  \node[above] at (.7,1.15) {$\kappa\gamma_1$};
  \node[above] at (3.7,1.45) {$\gamma_1(1-\underline v\kappa/s)$};
  \node[above] at (6.7,2.15) {$\gamma_1(1-s/h)$};
  \node[text=blue!70!black] at (8.5,1.5) {$\gamma_1/p$};
  \foreach \x in {.7,3.7,6.7,9.8} {\draw[gray] (\x,.07) -- (\x,-.07);}
  \node[below] at (.7,-.07) {$\underline v$};
  \node[below] at (3.7,-.07) {$s$};
  \node[below] at (6.7,-.07) {$h$};
  \node[below] at (9.8,-.07) {$1$};
 \end{scope}
\end{tikzpicture}
\caption{The optimal pricing policies with and without the auxiliary market $\delta_s$. Vertical lines represent probability masses and shaded regions represent densities. The figure is schematic.}
\label{fig:auxiliary-pricing-policies}
\end{figure}
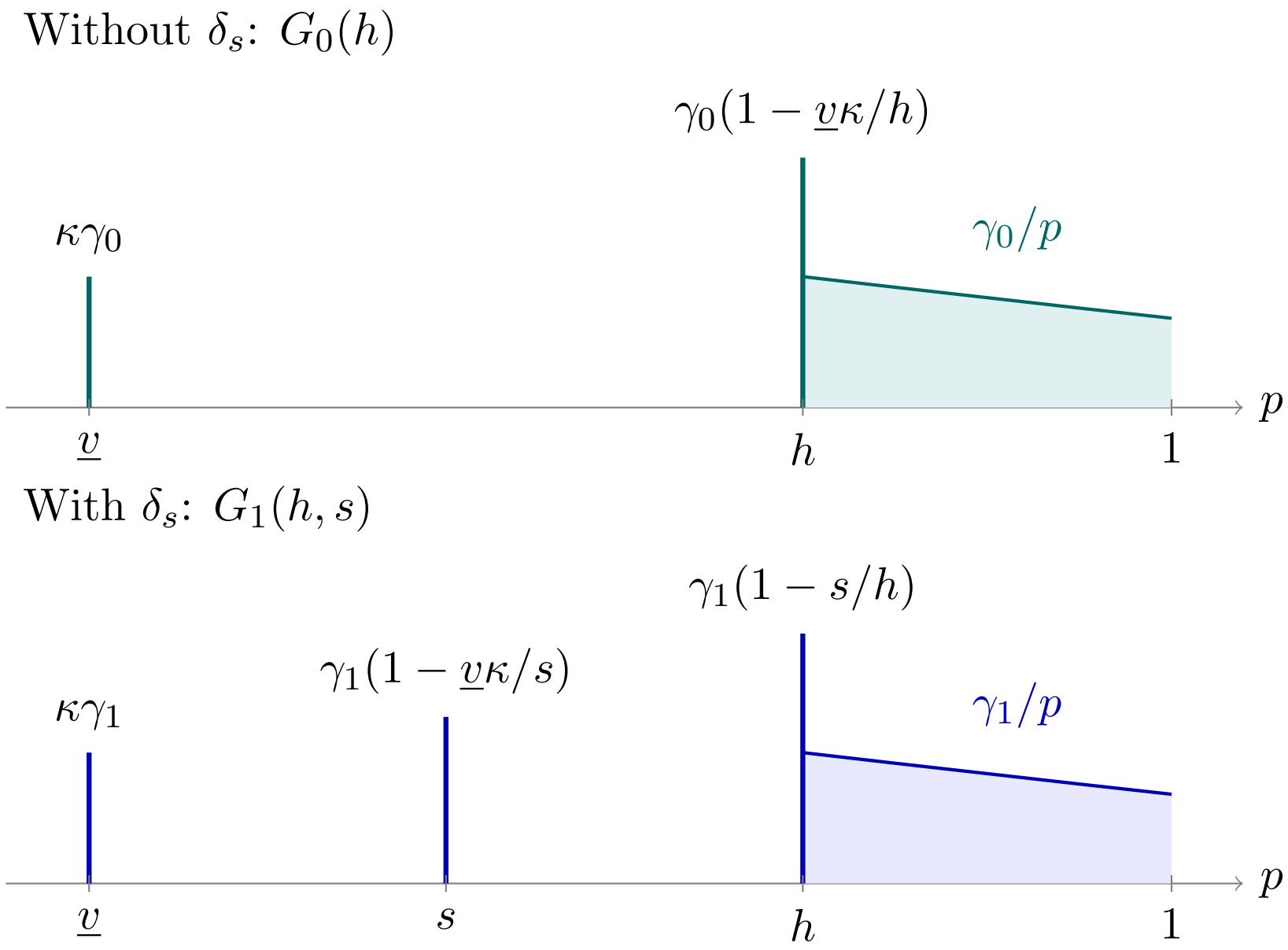

\shead{The remaining markets} We now show that the inclusion of the other refusing markets identified in Step 1 does not change the solutions to these pricing problems.

Using the revenue formula in Lemma~\ref{lem:robust-pricing}(i), observe that in any market $F$, the expected profit under $G_0(h)$ satisfies
\begin{equation}\label{eq:auxiliary-profit-without}
\begin{aligned}\frac{\pi_F(G_0(h))}{\gamma_0(h)}&=\underline v\kappa+(h-\underline v\kappa)D_F(h)+CS_F(h)\\&=hD_F(h)+CS_F(h)+\underline v\kappa[1-D_F(h)]\\&=\int_{[h,1]}v\,dF(v)+\underline v\kappa[1-D_F(h)].\end{aligned}
\end{equation}
Similarly, under $G_1(h,s)$,
\begin{equation}\label{eq:auxiliary-profit-with}
\begin{aligned}\frac{\pi_F(G_1(h,s))}{\gamma_1(h,s)}&=\underline v\kappa+(s-\underline v\kappa)D_F(s)+(h-s)D_F(h)+CS_F(h)\\&=\int_{[h,1]}v\,dF(v)+\underline v\kappa[1-D_F(h)]\\&\quad+(s-\underline v\kappa)[D_F(s)-D_F(h)].\end{aligned}
\end{equation}
Since $s<h$, demand is nonincreasing, and $0<\kappa<1$, the last term in \eqref{eq:auxiliary-profit-with} is nonnegative.

Consequently, under either pricing policy, the monopolist's expected profit, divided by the corresponding guarantee, is at least
\begin{equation}\label{eq:auxiliary-profit-lower-bound}
\int_{[h,1]}v\,dF(v)+\underline v\kappa[1-D_F(h)].
\end{equation}
Consider first a nonpoint market outside $\mathcal F_d$, other than $F^r$, that belongs to the refusal set. By Step 1, such a market has an optimal monopoly price $t^F>h$. Hence,
\[\begin{aligned}\int_{[h,1]}v\,dF(v)&\geq\int_{[t^F,1]}v\,dF(v)\\&\geq t^F D_F(t^F)\\&=\pi_F^*.\end{aligned}\]
It follows from \eqref{eq:auxiliary-profit-lower-bound} that both pricing policies deliver their respective guarantees in every such market.

Consider next a market $F\in\mathcal F_d$. The expression in \eqref{eq:auxiliary-profit-lower-bound} can be rewritten as
\[\begin{aligned}&\int_{[h,1]}v\,dF(v)+\underline v\kappa[1-D_F(h)]\\&=\int v\,dF(v)-\int_{[\underline v,h)}(v-\underline v\kappa)\,dF(v)\\&\geq\int v\,dF(v)-(h-\underline v\kappa).\end{aligned}\]
Recall that $h-\underline v\kappa=(h-\underline v)+\underline v(1-\kappa)$, where $\underline v(1-\kappa)=\frac{r(1-\underline v)}{1-r}$. By choosing $r$ sufficiently small, and subsequently choosing $e$ sufficiently small, we can ensure that $\underline v(1-\kappa)<\frac d4,\qquad h-\underline v<\frac d4$, where the latter inequality follows from \eqref{eq:refusal-cutoff-distance}.

Therefore, since $F\in\mathcal F_d$,
\[\begin{aligned}\int v\,dF(v)-(h-\underline v\kappa)&>\int v\,dF(v)-\frac d2\\&\geq\pi_F^*+\frac d2\\&>\pi_F^*.\end{aligned}\]
Thus, both pricing policies also deliver their respective guarantees in every market belonging to $\mathcal F_d$.

We have established that adding the remaining refusing markets identified in Step 1 does not change the optimal continuation pricing policy. The reason is that the optimal policies for the simpler pricing problems already guarantee the required fraction of informed monopoly profit in every additional refusing market.

Consequently, conditional on rejection by $F^r$, the monopolist's unique optimal continuation pricing policy is
\begin{equation}\label{eq:auxiliary-continuation-policy}
G=\begin{cases}G_0(h),&\delta_s\notin\mathcal R,\\G_0(h),&\delta_s\in\mathcal R,\ s\geq h,\\G_1(h,s),&\delta_s\in\mathcal R,\ s<h.\end{cases}
\end{equation}
When $s\geq h$, the inclusion or exclusion of $\delta_s$ does not change the pricing problem, because its profit constraint is implied by those of the neighboring point-mass markets above $h$. The same argument applies to $\delta_h$, regardless of whether its agent accepts or rejects.

\shead{Choosing the auxiliary market $\delta_s$ and its acceptance payoff} We are now in a position to choose $s$ and $u_s$ so that rejection by $F^r$ is impossible.

The key observation is that the cutoff $h$ is endogenous. It must satisfy the participation condition in \eqref{eq:refusal-point-mass-cutoff}:
\begin{equation}\label{eq:auxiliary-cutoff-condition}
\frac{\lambda CS_{\delta_h}(G)}h=e.
\end{equation}
We first determine this cutoff when $\delta_s$ is excluded from the refusal set, and then determine it when $\delta_s$ is included.

\emph{Suppose first that $G=G_0(h)$.} Under this pricing policy, the only price strictly below $h$ is $\underline v$, which is charged with probability $\kappa\gamma_0(h)$. Hence, $CS_{\delta_h}(G_0(h))=\kappa\gamma_0(h)(h-\underline v)$. Substituting into \eqref{eq:auxiliary-cutoff-condition}, we obtain $\lambda\kappa\gamma_0(h)\left(1-\frac{\underline v}{h}\right)=e$. Using the definition of $\gamma_0(h)$, this becomes
\begin{equation}\label{eq:auxiliary-cutoff-without}
\frac{\lambda\kappa(1-\underline v/h)}{1+\log(1/h)+\kappa(1-\underline v/h)}=e.
\end{equation}
The left-hand side is continuous and strictly increasing in $h$: as $h$ increases, $\kappa(1-\underline v/h)$ increases, whereas $1+\log(1/h)$ decreases. Moreover, the left-hand side equals zero at $h=\underline v$.

Therefore, for $e$ sufficiently small, there exists a unique $h_0\in(\underline v,1)$ satisfying \eqref{eq:auxiliary-cutoff-without}.

We choose the auxiliary market $\delta_s$ such that
\begin{equation}\label{eq:auxiliary-location}
\underline v<s<h_0.
\end{equation}
\emph{Suppose next that $G=G_1(h,s)$, with $h>s$.} Under this pricing policy, consumer surplus in market $\delta_h$ is generated by charging either $\underline v$ or $s$. Thus,
\[\begin{aligned}CS_{\delta_h}(G_1(h,s))&=\kappa\gamma_1(h,s)(h-\underline v)\\&\quad+\gamma_1(h,s)\left(1-\frac{\underline v\kappa}{s}\right)(h-s).\end{aligned}\]
Dividing by $h$ and simplifying yields
\[\frac{CS_{\delta_h}(G_1(h,s))}{h}=\gamma_1(h,s)\left[\kappa\left(1-\frac{\underline v}{s}\right)+1-\frac sh\right].\]
Therefore, the participation condition in \eqref{eq:auxiliary-cutoff-condition} becomes
\begin{equation}\label{eq:auxiliary-cutoff-with}
\frac{\lambda[\kappa(1-\underline v/s)+1-s/h]}{1+\log(1/h)+\kappa(1-\underline v/s)+1-s/h}=e.
\end{equation}
As in \eqref{eq:auxiliary-cutoff-without}, the left-hand side is continuous and strictly increasing in $h$.

At $h=s$, the left-hand sides of \eqref{eq:auxiliary-cutoff-without} and \eqref{eq:auxiliary-cutoff-with} coincide. Since $s<h_0$, their common value is strictly below $e$.

On the other hand, for every $h>s$,
\[\begin{aligned}&\kappa\left(1-\frac{\underline v}{s}\right)+1-\frac sh-\kappa\left(1-\frac{\underline v}{h}\right)\\&=\left(1-\frac sh\right)\left(1-\frac{\underline v\kappa}{s}\right)\\&>0.\end{aligned}\]
Consequently, at $h=h_0$, the left-hand side of \eqref{eq:auxiliary-cutoff-with} is strictly greater than the left-hand side of \eqref{eq:auxiliary-cutoff-without}, which equals $e$.

It follows that there exists a unique $h_1\in(s,h_0)$ satisfying \eqref{eq:auxiliary-cutoff-with}.

We have thus established that $\underline v<s<h_1<h_0<1$. We next compare the refusal payoffs of the agent in market $\delta_s$ under the two pricing policies $G_0(h_0)$ and $G_1(h_1,s)$.

For this purpose, observe from \eqref{eq:auxiliary-cutoff-without} that $\kappa\gamma_0(h_0)\left(1-\frac{\underline v}{h_0}\right)=\frac e\lambda$. Since the probabilities in $G_0(h_0)$ sum to one,
\[\gamma_0(h_0)\left[1+\log(1/h_0)+\kappa\left(1-\frac{\underline v}{h_0}\right)\right]=1.\]
Combining these two equalities yields $\gamma_0(h_0)[1+\log(1/h_0)]=1-\frac e\lambda$. Therefore, $\gamma_0(h_0)=\left(1-\frac e\lambda\right)\beta(h_0)$. Similarly, combining \eqref{eq:auxiliary-cutoff-with} with the definition of $\gamma_1(h_1,s)$ yields $\gamma_1(h_1,s)=\left(1-\frac e\lambda\right)\beta(h_1)$. Since $h_1<h_0$ and $\beta$ is strictly increasing,
\begin{equation}\label{eq:auxiliary-guarantee-order}
\gamma_1(h_1,s)<\gamma_0(h_0).
\end{equation}
In both pricing policies, the only price strictly below $s$ is $\underline v$. Consequently,
\[\lambda CS_{\delta_s}(G_0(h_0))=\lambda\kappa\gamma_0(h_0)(s-\underline v),\]
whereas
\[\lambda CS_{\delta_s}(G_1(h_1,s))=\lambda\kappa\gamma_1(h_1,s)(s-\underline v).\]
By \eqref{eq:auxiliary-guarantee-order}, $\lambda CS_{\delta_s}(G_1(h_1,s))<\lambda CS_{\delta_s}(G_0(h_0))$. Thus, including $\delta_s$ in the refusal set reduces the agent's refusal payoff in that market.

We choose its acceptance payoff $u_s$ to lie strictly between these two refusal payoffs:
\begin{equation}\label{eq:auxiliary-acceptance-payoff}
\begin{aligned}\lambda\kappa\gamma_1(h_1,s)(s-\underline v)&<u_s\\&<\lambda\kappa\gamma_0(h_0)(s-\underline v).\end{aligned}
\end{equation}
Notice that this choice satisfies the restriction $0<u_s<es$ imposed in Table~\ref{tab:acceptance-payoffs}. Indeed, since $s<h_0$,
\[\begin{aligned}\frac{u_s}{s}&<\lambda\kappa\gamma_0(h_0)\left(1-\frac{\underline v}{s}\right)\\&<\lambda\kappa\gamma_0(h_0)\left(1-\frac{\underline v}{h_0}\right)\\&=e,\end{aligned}\]
where the last equality follows from \eqref{eq:auxiliary-cutoff-without}.

\shead{Ruling out rejection by $F^r$} Recall that we have supposed, toward a contradiction, that $F^r$ rejects.

If the agent in market $\delta_s$ accepts with probability one, then by \eqref{eq:auxiliary-continuation-policy} the continuation pricing policy must be $G_0(h)$. The participation condition in \eqref{eq:auxiliary-cutoff-condition} requires $h=h_0$. However, by our choice of $u_s$, $\lambda CS_{\delta_s}(G_0(h_0))>u_s$. Hence, the agent strictly prefers to reject, a contradiction.

Suppose instead that the agent in market $\delta_s$ rejects with positive probability.

If $s\geq h$, then by \eqref{eq:auxiliary-continuation-policy} the continuation pricing policy is again $G_0(h)$. This requires $h=h_0>s$, contradicting $s\geq h$.

If $s<h$, then the continuation pricing policy must be $G_1(h,s)$. The participation condition in \eqref{eq:auxiliary-cutoff-condition} requires $h=h_1$. However, by our choice of $u_s$, $\lambda CS_{\delta_s}(G_1(h_1,s))<u_s$. Hence, the agent strictly prefers to accept, again a contradiction.

Neither acceptance with probability one nor rejection with positive probability by the agent in market $\delta_s$ is consistent with rejection by $F^r$.

We conclude that the agent in market $F^r$ accepts in every equilibrium.

\shead{Step 3. Establishing acceptance in the remaining markets}

We have established that the agent in market $F^r$ accepts in every equilibrium. By his participation condition,
\[r\lambda CS_{\delta_1}(G)=\lambda CS_{F^r}(G)\leq U_{F^r}=\frac{r\delta_0}{4}.\]
Since consumer surplus in any market is bounded above by that in market $\delta_1$, it follows that
\begin{equation}\label{eq:remaining-markets-surplus-bound}
\lambda CS_F(G)\leq\lambda CS_{\delta_1}(G)\leq\frac{\delta_0}{4}\qquad\text{for every }F\in\mathcal F.
\end{equation}
By construction, the acceptance payoff of every agent in a market belonging to $\mathcal F_d$ is at least $\delta_0-\omega>\delta_0/2$, whereas that of every remaining nonpoint market, other than $F^r$, is at least $W_F-\pi_F^*+\varepsilon-\omega>\delta_0/4$. Hence, by \eqref{eq:remaining-markets-surplus-bound}, all these agents strictly prefer to accept.

\shead{Participation in the auxiliary market $\delta_s$} We next show that the agent in market $\delta_s$ also strictly prefers to accept. Since $CS_{\delta_t}(G)=\int(t-p)^+dG(p)$ is convex in $t$ and equals zero at $t=\underline v$, we have
\[\begin{aligned}\lambda CS_{\delta_s}(G)&\leq\frac{s-\underline v}{1-\underline v}\lambda CS_{\delta_1}(G)\\&\leq\frac{\delta_0(s-\underline v)}{4(1-\underline v)},\end{aligned}\]
where the last inequality follows from \eqref{eq:remaining-markets-surplus-bound}.

On the other hand, recall from \eqref{eq:auxiliary-acceptance-payoff} that $u_s>\lambda\kappa\gamma_1(h_1,s)(s-\underline v)$. Since $G_{\underline v}$ guarantees a fraction $\beta(\underline v)$ of informed monopoly profit over the entire class $\mathcal F$, we have $\gamma_1(h_1,s)\geq\beta(\underline v)$. Moreover, our restriction on $r$ ensures that $\kappa>1/2$. Consequently, $u_s>\frac{\lambda\beta(\underline v)}2(s-\underline v)$. By choosing $\delta_0<\lambda\beta(\underline v)(1-\underline v)$, we ensure that $\lambda CS_{\delta_s}(G)<u_s$. Thus, the agent in market $\delta_s$ strictly prefers to accept.

\shead{Participation in ordinary point-mass markets} It remains to rule out rejection by agents in ordinary point-mass markets. Suppose, toward a contradiction, that the agent in some market $\delta_t$, with $t\notin\{s,1\}$, rejects with positive probability.

Recall that $\lambda CS_{\delta_t}(G)/t$ is continuous and nondecreasing in $t$, and is strictly increasing whenever it is positive. Since it equals zero at $t=\underline v$ and the acceptance payoff in market $\delta_t$ is $et$, there exists a unique cutoff $h\in(\underline v,1)$ satisfying
\begin{equation}\label{eq:remaining-point-mass-cutoff}
\lambda CS_{\delta_h}(G)=eh.
\end{equation}
Every ordinary point-mass market above $h$ strictly prefers rejection, whereas every ordinary point-mass market below $h$ strictly prefers acceptance.

Since all other markets except $\delta_1$ accept, the refusal set consists of the point-mass markets above $h$, possibly excluding $\delta_s$, and possibly including $\delta_h$.

By Lemma~\ref{lem:robust-pricing}, the monopolist's unique optimal continuation pricing policy over the point-mass markets above $h$ is $G_h$. Excluding $\delta_s$ does not affect this conclusion: if $s>h$, its profit constraint is implied by those of point-mass markets with valuations approaching $s$ from above. Similarly, including or excluding $\delta_h$ does not change the optimal continuation pricing policy.

Hence, $G=G_h$. But since $G_h$ assigns probability one to prices weakly above $h$, we have $CS_{\delta_h}(G_h)=0$, contradicting \eqref{eq:remaining-point-mass-cutoff}.

Therefore, no ordinary point-mass market rejects.

We conclude that, in every equilibrium, the agent rejects if and only if $F=\delta_1$, and the monopolist charges price one following rejection. By the intended-equilibrium payoff bound in Section~\ref{sec:value}, the monopolist consequently obtains at least $\alpha W_F$ in every market and every equilibrium.

\shead{Choice of parameters} To summarize, for any target $\alpha\in(0,1)$, choose $d,\varepsilon,\tau>0$ sufficiently small that $\varepsilon<\underline v/4$ and $d+\varepsilon+\tau<(1-\alpha)\underline v$. Subsequently, choose
\[\begin{aligned}0<\delta_0&<\min\left\{\frac{\varepsilon}{2},\lambda\beta(\underline v)(1-\underline v)\right\},\\0<r&<\frac{\underline v\beta(\underline v)}2,\qquad\frac{r(1-\underline v)}{1-r}<\frac d4.\end{aligned}\]
Then choose $e>0$ sufficiently small that
\[e<\min\left\{\frac{\delta_0}{4},\frac{\lambda\beta(\underline v)(1-\underline v)}2,\frac{\beta(\underline v)\varepsilon}{4},\frac{\lambda\beta(\underline v)d}{8}\right\}.\]
These restrictions ensure that all the preceding arguments hold. Finally, choose $s$ and $u_s$ as in Step 2 and take $0<\omega<\delta_0/2$.

This completes the proof of the second part of Theorem~\ref{thm:value}.
\end{proof}

\subsection{Proof of Lemma~\ref{lem:contract-implementation}}\label{app:proof-contract-implementation}

\begin{proof}

We construct a contract that sells the pricing rights to the agent at a fee that depends on his report. Occasionally, the monopolist charges test prices to verify the agent's reports. We first describe the available reports and their associated fees, then specify the verification technology and establish the agent's reporting incentives.

\shead{Step 1. Reports and fees}

We distinguish between ordinary nonpoint markets, ordinary point-mass markets, and the three exceptional markets \(F^r,\delta_s\), and \(\delta_1\).

\shead{Ordinary nonpoint markets} Recall that these are markets other than \(F^r\) in which consumers have heterogeneous valuations. We wish to charge a fee approximately equal to

% Appendix A.4: continue native equation numbering.
\begin{equation}\label{eq:certificate-target-fee}
L_F:=
\begin{cases}
W_F-\delta_0,&F\in\mathcal F_d,\\
\pi_F^*-\varepsilon,&F\notin\mathcal F_d.
\end{cases}
\end{equation}

For convenience, we define \(L_F\) by \eqref{eq:certificate-target-fee} for all \(F\in\mathcal F\), even though these fees are intended only for ordinary nonpoint markets.

Rather than requiring the agent to report \(L_F\) exactly, we allow him to apply for a fee from a finite grid of nonnegative fee levels with mesh \(\omega\) and highest level strictly above one. To qualify for a particular fee \(y\), the agent must provide a finite list of test prices and intervals containing the corresponding sales quantities. Every valuation distribution consistent with these predictions must be an ordinary nonpoint market satisfying \(L_F<y\).

We refer to such a list as a \emph{certificate}. A certificate is valid in market \(F\) if all its sales predictions are correct.

The following observation establishes that the agent can always obtain a fee arbitrarily close to \(L_F\) by providing a valid certificate.

First, both \(\pi_F^*\) and \(W_F\) are continuous in \(F\) under weak convergence. To see this, suppose \(F_n\) converges weakly to \(F\). Consumer surplus converges uniformly in price. Moreover, monopoly profit is jointly upper semicontinuous in the valuation distribution and the price. By compactness of the price interval, it follows that

\[
\limsup_{n\to\infty}\pi_{F_n}^*\leq\pi_F^*,
\qquad
\limsup_{n\to\infty}W_{F_n}\leq W_F.
\]

For the reverse inequalities, consider a price that maximizes monopoly profit or joint payoff under \(F\). If this price is strictly above \(\underline v\), it can be approximated from below by prices at which \(F\) has no atom. At each such price, demand converges under weak convergence. Taking these prices sufficiently close to the optimal price establishes the reverse inequalities. If the optimal price is \(\underline v\), demand at that price equals one under every valuation distribution, and the reverse inequalities follow directly.

Since \(\int v\,dF(v)\) is also continuous in \(F\), the set \(\mathcal F_d\) is closed. Moreover, \(W_F-\delta_0>\pi_F^*-\varepsilon\), since \(W_F\geq\pi_F^*\) and \(\delta_0<\varepsilon/2\). Thus, \(L_F\) is upper semicontinuous in \(F\).

Consequently, for any fee \(y\), the set

\begin{equation}\label{eq:certificate-open-set}
\left\{
F\in\mathcal F:
L_F<y,\ F\neq F^r,\
F\text{ is not a point-mass distribution}
\right\}
\end{equation}

is open in the weak topology.

Consider any market \(F\) belonging to this set. By specifying demand at sufficiently many prices with sufficient precision, the agent can ensure that every distribution consistent with these predictions belongs to an arbitrarily small weak neighborhood of \(F\).

To see this, consider a grid of prices \(\underline v=p_0<p_1<\cdots<p_n=1\), with maximum distance \(\Delta\) between adjacent prices. Suppose a distribution \(\widehat F\) satisfies \(|D_F(p_i)-D_{\widehat F}(p_i)|<\zeta\) at every grid price other than \(\underline v\), where demand is always one. By monotonicity of demand, for any \(p\in(p_i,p_{i+1})\), \(|D_F(p)-D_{\widehat F}(p)| \leq \zeta+D_F(p_i)-D_F(p_{i+1}).\)

Integrating over the price interval yields

\begin{equation}\label{eq:certificate-wasserstein-bound}
\int_{\underline v}^1
|D_F(p)-D_{\widehat F}(p)|\,dp
\leq \zeta(1-\underline v)+\Delta.
\end{equation}

The left-hand side is the Wasserstein distance between \(F\) and \(\widehat F\), which metrizes weak convergence on \([\underline v,1]\).

Hence, by choosing \(\Delta\) and \(\zeta\) sufficiently small, the agent can provide a valid certificate establishing that his market belongs to \eqref{eq:certificate-open-set}.

It follows that, in any ordinary nonpoint market \(F\), the lowest fee for which a valid certificate exists, denoted by \(f_F\), satisfies \(L_F<f_F\leq L_F+\omega\).

In particular,

\[
W_F-f_F\in
\begin{cases}
[\delta_0-\omega,\delta_0],
&F\in\mathcal F_d,\\
[W_F-\pi_F^*+\varepsilon-\omega,\,
W_F-\pi_F^*+\varepsilon],
&F\notin\mathcal F_d.
\end{cases}
\]

These are precisely the acceptance-payoff intervals specified in Table~\ref{tab:acceptance-payoffs}.

\shead{Ordinary point-mass markets} We also allow the agent to report that all consumers have valuation \(t\), where \(t\in[\underline v,1)\setminus\{s\}\). The fee associated with such a report is \((1-e)t\).

The two additional predictions are fixed by the reported distribution \(\delta_t\): sales at price \((s+t)/2\) are predicted to be \(\one_{\{t>s\}}\), and sales at price \((1+t)/2\) are predicted to be zero. The agent cannot choose these predictions independently.

The first price distinguishes the reported distribution from \(\delta_s\), while the second distinguishes it from \(\delta_1\). An agent whose market is indeed \(\delta_t\) can always make both predictions correctly.

These two additional tests will allow us to distinguish the exceptional point-mass markets from ordinary point-mass markets, even when their valuations are arbitrarily close.

\shead{Exceptional markets} Finally, the agent may report that his market is \(F^r\) or \(\delta_s\). The corresponding fees are

\[
f^r=W_{F^r}-\frac{r\delta_0}{4},
\qquad
f^s=s-u_s.
\]

We also include a report under which the monopolist charges price one and the agent pays the monopolist one. This report gives the agent utility \(-1\) in every market. We will establish that it is optimal conditional on acceptance only in market \(\delta_1\).

\shead{Step 2. Pricing policies and transfers}

Every report other than the last report described above specifies a recommended price \(p_0\), in addition to its associated fee \(f\) and sales predictions.

The monopolist charges the recommended price with probability \(1-\eta\), draws a price uniformly from \([\underline v,1]\) with probability \(\eta/2\), and charges a verification price with probability \(\eta/2\), where \(0<\eta<\min\{1,\tau\}\).

For an ordinary nonpoint report, the verification price is drawn uniformly from the prices specified in the certificate. For an ordinary point-mass report, it is drawn uniformly from its two additional test prices. For a report of either exceptional market \(F^r\) or \(\delta_s\), the verification price is simply \(\underline v\).

The transfer is designed to achieve three objectives: give the agent the incentive to choose a price that maximizes joint payoff, collect the fee associated with his report, and penalize incorrect sales predictions.

\shead{Selling the pricing rights} Let \(G_z\) denote the entire pricing policy associated with a report \(z\). Whenever the recommended price \(p_0\) is charged on the recommendation branch, the monopolist transfers \(p_0q/(1-\eta)\) to the agent, where \(q\) is realized sales. The expected value of this transfer equals \(\pi_F(p_0)\).

However, occasionally charging test prices also changes the consumer surplus that the agent obtains. To preserve his incentive to choose a price that maximizes joint payoff, we compensate for this change through an additional transfer.

Specifically, the desired adjustment to his expected utility is

\[
\lambda\left[
CS_F(p_0)-CS_F(G_z)
\right].
\]

Using the definition of consumer surplus and changing the order of integration, we obtain

\begin{equation}\label{eq:verification-surplus-difference}
\begin{aligned}
CS_F(p_0)-CS_F(G_z)
&=\int_{p_0}^1D_F(u)\,du\\
&\quad-\int\int_p^1D_F(u)\,du\,dG_z(p)\\
&=\int_{\underline v}^1D_F(u)
\left[
\mathbf 1_{\{u\geq p_0\}}
-G_z([\underline v,u])
\right]du.
\end{aligned}
\end{equation}

The right-hand side can be implemented using realized sales at the uniformly drawn price. Specifically, on the uniform-price branch, the monopolist makes an additional transfer

\begin{equation}\label{eq:verification-surplus-transfer}
\frac{2\lambda(1-\underline v)}{\eta}
q\left[
\mathbf 1_{\{p\geq p_0\}}
-G_z([\underline v,p])
\right].
\end{equation}

Since this branch occurs with probability \(\eta/2\), the expected value of \eqref{eq:verification-surplus-transfer} is exactly \(\lambda[CS_F(p_0)-CS_F(G_z)]\).

Thus, after subtracting the fee \(f\) from the agent's transfer in every outcome, his expected utility, before accounting for penalties for incorrect sales predictions, equals

\begin{equation}\label{eq:verification-unpenalized-payoff}
\pi_F(p_0)+\lambda CS_F(p_0)-f.
\end{equation}

This construction effectively sells the pricing rights to the agent while preserving his pricing incentives despite occasional verification.

\shead{Verifying sales predictions} We impose two types of penalties.

First, suppose the agent's report specifies \(n\) sales predictions to be tested on the verification branch. Whenever the selected prediction is incorrect, the agent pays a penalty of \(8n/\eta\). Each incorrect prediction therefore carries an expected penalty of \(\frac{\eta}{2}\frac1n\frac{8n}{\eta}=4.\)

This penalty applies to the predictions in an ordinary nonpoint report's certificate and to the two additional predictions in an ordinary point-mass report.

Second, for reports claiming that the valuation distribution is an ordinary point mass, \(\delta_s\), or \(F^r\), we also test the reported demand curve at the uniformly drawn price. For any two distributions \(F\) and \(\widehat F\), define

\[
m(F,\widehat F):=
\operatorname{Leb}\{p\in[\underline v,1]:
D_F(p)\neq D_{\widehat F}(p)\}.
\]

If realized sales on the uniform-price branch differ from those predicted by the reported distribution \(\widehat F\), the agent pays an additional penalty of \(2K(1-\underline v)/\eta\), where \(K>1\) is a constant to be chosen below.

Since the probability of detecting such a misreport is \(\eta m(F,\widehat F)/[2(1-\underline v)]\), the expected penalty is \(Km(F,\widehat F)\).

Combining these transfers and penalties, the agent's expected payoff from a report specifying a recommended price \(p_0\) and a fee \(f\) is

\begin{equation}\label{eq:verification-report-payoff}
\pi_F(p_0)+\lambda CS_F(p_0)
-f-Km(F,\widehat F)-4N,
\end{equation}

where \(N\) is the number of incorrect sales predictions. The mismatch term \(Km(F,\widehat F)\) is omitted for ordinary nonpoint reports, and the term \(4N\) is omitted for reports of the exceptional markets \(F^r\) and \(\delta_s\).

Notice that neither the expected fee nor the expected penalties depend on the recommended price \(p_0\). Consequently, for any given report of demand and associated fee, the agent optimally recommends a price that maximizes joint payoff.

The maximum payoff obtainable under such a report is therefore \(W_F\) minus the fee and expected penalties associated with the report.

\shead{Observability of transfers} The model allows transfers to depend on the report, realized price, and realized sales, but not on which branch of the pricing lottery generated the realized price.

Our transfer scheme satisfies this restriction. If the same price can be charged on both the recommendation and verification branches, the monopolist simply replaces their branch-specific transfers with their probability-weighted average conditional on that price. This preserves the expected transfer in every market because sales depend only on the realized price. The uniform-price branch assigns zero probability to each of the finitely many prices used on the other branches.

Thus, the entire transfer scheme can be expressed as a function \(T_z(p,q)\), as required by our model.

\shead{Step 3. The agent's reporting incentives}

We now establish that the agent optimally selects a report that delivers the acceptance payoff specified in Table~\ref{tab:acceptance-payoffs}.

By \eqref{eq:verification-report-payoff}, the agent's reporting problem is equivalent to minimizing the sum of the fee and expected penalties. We refer to this sum as the effective fee.

All fees associated with valid reports are nonnegative. Moreover, since \(W_F\leq1\), any report containing an incorrect prediction on the verification branch gives the agent expected utility of at most \(1-4=-3\). Such a report is strictly worse than the report that gives utility \(-1\).

It remains to consider deviations that are not necessarily detected by the verification branch.

\shead{Ordinary nonpoint markets} Consider an ordinary nonpoint market \(F\). Recall that the lowest fee for which the agent can provide a valid certificate is \(f_F\), with \(L_F<f_F\leq L_F+\omega\).

Since \(L_F\leq W_F-\delta_0\), we have \(W_F-f_F\geq\delta_0-\omega>0\).

We first show that the agent cannot benefit from reporting an ordinary point-mass market \(\delta_t\).

Observe that

\[
W_F
\leq\int v\,dF(v)
\leq t+\int_t^1D_F(p)\,dp
\leq t+m(F,\delta_t),
\]

where the last inequality follows because demand under \(\delta_t\) is zero at every price strictly above \(t\).

Hence,

\[
f_F
\leq W_F-\delta_0+\omega
\leq t+m(F,\delta_t)-\delta_0+\omega.
\]

By contrast, reporting \(\delta_t\) gives an effective fee of at least \((1-e)t+Km(F,\delta_t)\). Subtracting \(f_F\) from this effective fee, we obtain

\[
\begin{aligned}
&(1-e)t+Km(F,\delta_t)-f_F\\
&\qquad\geq
(K-1)m(F,\delta_t)+\delta_0-\omega-et\\
&\qquad\geq\delta_0-\omega-e\\
&\qquad>0,
\end{aligned}
\]

where the last inequality follows from our parameter restrictions. Thus, reporting an ordinary point-mass market is strictly unprofitable.

We next show that the agent cannot benefit from reporting either \(F^r\) or \(\delta_s\).

Since both exceptional markets lie outside \(\mathcal F_d\), their fees satisfy

\[
\begin{aligned}
f^r-L_{F^r}
&=W_{F^r}-\pi_{F^r}^*
+\varepsilon-\frac{r\delta_0}{4}
>\omega,\\
f^s-L_{\delta_s}
&=\varepsilon-u_s
>\omega.
\end{aligned}
\]

Consider either exceptional distribution, denoted by \(\widehat F\), and let \(\widehat f\) denote its associated fee. By upper semicontinuity of \(L_F\), there exists a weak neighborhood of \(\widehat F\) such that \(L_F+\omega<\widehat f\) for every distribution \(F\) in that neighborhood.

Therefore, in any ordinary nonpoint market sufficiently close to \(\widehat F\), the fee \(f_F\) associated with a valid certificate is already strictly lower than \(\widehat f\). The agent cannot benefit from reporting \(\widehat F\), even without a penalty for misreporting.

For markets outside this neighborhood, the Wasserstein distance from \(\widehat F\) is bounded away from zero. Since \(m(F,\widehat F) \geq \int_{\underline v}^1 |D_F(p)-D_{\widehat F}(p)|\,dp,\) the mismatch measure is also bounded away from zero. By choosing \(K\) sufficiently large, the expected penalty \(Km(F,\widehat F)\) exceeds one. Reporting \(\widehat F\) is therefore strictly unprofitable in these markets as well.

We conclude that, in every ordinary nonpoint market, the agent optimally provides a valid certificate for the lowest available fee \(f_F\) and recommends a price that maximizes joint payoff. His maximum acceptance payoff is \(W_F-f_F\), as desired.

\shead{Ordinary point-mass markets} Consider next an ordinary point-mass market \(\delta_v\), where \(v\notin\{s,1\}\). Reporting truthfully gives the agent utility \(v-(1-e)v=ev>0\).

Since no point-mass market qualifies for an ordinary nonpoint report, every such report must contain at least one incorrect sales prediction. It is therefore strictly unprofitable.

Reporting another ordinary point-mass market \(\delta_t\) gives an effective fee of at least \((1-e)t+K|v-t|\), since \(m(\delta_v,\delta_t)=|v-t|\). The difference between this effective fee and the truthful fee is \((1-e)(t-v)+K|v-t|>0 \qquad\text{whenever }t\neq v,\) where the inequality follows from \(K>1\).

Nor can the agent benefit from reporting the exceptional market \(\delta_s\). Since \(u_s<es\), the fee associated with reporting \(\delta_s\) exceeds \((1-e)s\). The same argument therefore establishes that reporting \(\delta_s\) is strictly unprofitable.

Finally, demand under \(F^r\) is strictly between zero and one at every interior price, whereas demand in any point-mass market is either zero or one. Hence, \(m(\delta_v,F^r)=1-\underline v\). By choosing \(K\) sufficiently large that \(K(1-\underline v)>4\), we ensure that reporting \(F^r\) is also strictly unprofitable.

Thus, in every ordinary point-mass market, the agent optimally reports his true valuation distribution and obtains acceptance utility \(ev\).

\shead{The auxiliary markets \(F^r\) and \(\delta_s\)} Consider first the agent in market \(\delta_s\). Reporting truthfully gives him utility \(u_s>0\).

Every ordinary nonpoint report contains an incorrect prediction. Moreover, every ordinary point-mass report \(\delta_t\) contains an incorrect prediction at price \((s+t)/2\), regardless of how close \(t\) is to \(s\). Neither deviation is profitable.

Reporting \(F^r\) is also unprofitable because \(m(\delta_s,F^r)=1-\underline v\) and \(K(1-\underline v)>4\).

Similarly, in market \(F^r\), reporting truthfully gives the agent utility \(r\delta_0/4>0\). Every ordinary nonpoint report contains an incorrect prediction, and every ordinary point-mass report contains an incorrect prediction because its predicted sales at the additional test prices are either zero or one, whereas realized sales equal \(r\). Finally, reporting \(\delta_s\) incurs an expected penalty of \(K(1-\underline v)>4\).

Consequently, both auxiliary agents optimally report their true markets and obtain their specified acceptance payoffs.

\shead{Market \(\delta_1\)} In this market, every ordinary nonpoint report contains an incorrect prediction. Moreover, every ordinary point-mass report \(\delta_t\) contains an incorrect prediction at price \((1+t)/2\): predicted sales are zero, whereas realized sales equal one.

Reporting either of the auxiliary markets is also unprofitable. Since \(m(\delta_1,F^r)=1-\underline v\) and \(m(\delta_1,\delta_s)=1-s\), choosing \(K\) sufficiently large that \(K(1-s)>4\), in addition to our earlier restrictions, ensures that both reports yield utility below \(-1\).

Therefore, the agent's optimal report conditional on acceptance is the report under which he pays the monopolist one and the monopolist charges price one. His maximum acceptance payoff is exactly \(-1\).

This establishes part (i) of Lemma~\ref{lem:contract-implementation}.

\shead{Step 4. The cost of verification}

We have established that in every market other than \(\delta_1\), every optimal report specifies a joint-payoff-maximizing price, generates no penalties for misreporting, and gives the agent the acceptance payoff specified in Table~\ref{tab:acceptance-payoffs}.

Since the monopolist charges the recommended price with probability \(1-\eta\), and joint payoff is nonnegative at every price, the expected joint payoff under an optimal report is at least \((1-\eta)W_F\).

Subtracting the agent's acceptance payoff from the expected joint payoff, the monopolist obtains expected net profit of at least

\[
(1-\eta)W_F-U_F
\geq W_F-U_F-\tau,
\]

where the inequality follows from \(W_F\leq1\) and \(\eta<\tau\).

Thus, the desired acceptance-payoff schedule can be implemented while sacrificing arbitrarily little joint payoff.

Finally, the contract satisfies the measurability, integrability, and attainment conditions imposed in Section~\ref{sec:informed-agent}. Equip \(\mathcal F\) with the Borel sigma algebra of the weak topology and the report spaces with their countable/Euclidean disjoint-union Borel structures. Certificates may be restricted to rational test prices and rational interval endpoints, so their collection is countable. Since \(F\mapsto D_F(p)\) is Borel for every fixed \(p\), each certificate's validity is a Borel condition. In every ordinary nonpoint market, select the lowest fee level admitting a valid certificate and then the first valid certificate at that fee in a fixed enumeration; both selections are Borel. For the recommended price, select the least maximizer of \(J(F,p):=\pi_F(p)+\lambda CS_F(p)\). This objective is jointly upper semicontinuous, and its maximum \(W_F\) is continuous in \(F\), as established above. Its argmax therefore has nonempty compact sections, and the least maximizer is Borel: for any \(t\in[\underline v,1]\), its sublevel set is
\[
\left\{F:\max_{p\in[\underline v,t]}J(F,p)=W_F\right\},
\]
which is closed. The point-mass parameter is a continuous coordinate on the point-mass family, and the remaining exceptional markets are singletons, so their explicit optimal reports combine with these selections to give a measurable reporting strategy. The pricing kernels and transfers are Borel as well, since their finite tests, equality tests, and parameterized integrals are Borel.

Each individual report involves finitely many tests and bounded transfers, and hence induces a finite expected absolute transfer in every market. For any admissible randomized reporting strategy, expected utility is the average of its pure-report utilities and cannot exceed their attained maximum. A maximizing mixture is therefore supported almost surely on optimal pure reports: the nonnegative gap from the pure-report maximum must have expectation zero.

Although penalties need not be uniformly bounded across all reports, optimal reports incur no penalties for misreporting. Their fees are bounded by \(1+\omega\), and their transfers satisfy \(|T|\leq 1/(1-\eta)+2\lambda(1-\underline v)/\eta+1+\omega\) almost surely in the agent's market. This bound is preserved when coincident branches are averaged conditional on the realized price. Thus, optimal mixtures are integrable and inherit the same profit bound.

This completes the proof of Lemma~\ref{lem:contract-implementation}.
\end{proof}

\clearpage
\begingroup
\setlength{\bibhang}{1em}
\setlength{\bibsep}{0.25\baselineskip}

\endgroup


\begin{thebibliography}{99}
\bibitem[Ben-Porath et~al.(2014)Ben-Porath, Dekel, and Lipman]{bdl}\hypertarget{ref-bdl}{}Ben-Porath, E., E. Dekel, and B. L. Lipman (2014). \href{https://doi.org/10.1257/aer.104.12.3779}{Optimal allocation with costly verification}. \emph{American Economic Review} 104(12), 3779--3813.

\bibitem[Bergemann and Schlag(2008)]{bs}\hypertarget{ref-bs}{}Bergemann, D., and K. H. Schlag (2008). \href{https://doi.org/10.1162/JEEA.2008.6.2-3.560}{Pricing without priors}. \emph{Journal of the European Economic Association} 6(2--3), 560--569.

\bibitem[Caillaud and Robert(2005)]{cr}\hypertarget{ref-cr}{}Caillaud, B., and J. Robert (2005). \href{https://doi.org/10.1007/s10058-005-0125-y}{Implementation of the revenue-maximizing auction by an ignorant seller}. \emph{Review of Economic Design} 9(2), 127--143.

\bibitem[\c{C}elik and Peters(2011)]{cp11}\hypertarget{ref-cp11}{}\c{C}elik, G., and M. Peters (2011). \href{https://doi.org/10.1016/j.geb.2011.03.009}{Equilibrium rejection of a mechanism}. \emph{Games and Economic Behavior} 73(2), 375--387.

\bibitem[Cramton and Palfrey(1995)]{cp95}\hypertarget{ref-cp95}{}Cramton, P. C., and T. R. Palfrey (1995). \href{https://doi.org/10.1006/game.1995.1032}{Ratifiable mechanisms: Learning from disagreement}. \emph{Games and Economic Behavior} 10(2), 255--283.

\bibitem[Cr\'emer and McLean(1985)]{cm85}\hypertarget{ref-cm85}{}Cr\'emer, J., and R. P. McLean (1985). \href{https://doi.org/10.2307/1911240}{Optimal selling strategies under uncertainty for a discriminating monopolist when demands are interdependent}. \emph{Econometrica} 53(2), 345--361.

\bibitem[Cr\'emer and McLean(1988)]{cm88}\hypertarget{ref-cm88}{}Cr\'emer, J., and R. P. McLean (1988). \href{https://doi.org/10.2307/1913096}{Full extraction of the surplus in Bayesian and dominant strategy auctions}. \emph{Econometrica} 56(6), 1247--1257.

\bibitem[Eren and Maglaras(2010)]{em}\hypertarget{ref-em}{}Eren, S. S., and C. Maglaras (2010). \href{https://doi.org/10.1057/rpm.2009.41}{Monopoly pricing with limited demand information}. \emph{Journal of Revenue and Pricing Management} 9, 23--48.

\bibitem[Feng et~al.(2021)Feng, Hartline, and Li]{fhl}\hypertarget{ref-fhl}{}Feng, Y., J. D. Hartline, and Y. Li (2021). \href{https://doi.org/10.1145/3406325.3451057}{Revelation gap for pricing from samples}. In \emph{Proceedings of the 53rd Annual ACM SIGACT Symposium on Theory of Computing}, 1438--1451.

\bibitem[Halac and Yared(2020)]{hy}\hypertarget{ref-hy}{}Halac, M., and P. Yared (2020). \href{https://doi.org/10.1086/710560}{Commitment versus flexibility with costly verification}. \emph{Journal of Political Economy} 128(12), 4523--4573.

\bibitem[Hartline and Roughgarden(2014)]{hr}\hypertarget{ref-hr}{}Hartline, J. D., and T. Roughgarden (2014). \href{https://arxiv.org/abs/1412.8518}{Optimal platform design}. Working paper, arXiv:1412.8518, Theorem~2.1.

\bibitem[Jullien et~al.(2017)Jullien, Pouyet, and Sand-Zantman]{jps}\hypertarget{ref-jps}{}Jullien, B., J. Pouyet, and W. Sand-Zantman (2017). \href{https://doi.org/10.1111/1756-2171.12196}{An offer you can't refuse: Early contracting with endogenous threat}. \emph{The RAND Journal of Economics} 48(3), 733--748.

\bibitem[McAfee and Reny(1992)]{mr}\hypertarget{ref-mr}{}McAfee, R. P., and P. J. Reny (1992). \href{https://doi.org/10.2307/2951601}{Correlated information and mechanism design}. \emph{Econometrica} 60(2), 395--421.

\bibitem[Segal(2003)]{segal}\hypertarget{ref-segal}{}Segal, I. (2003). \href{https://doi.org/10.1257/000282803322156963}{Optimal pricing mechanisms with unknown demand}. \emph{American Economic Review} 93(3), 509--529.

\bibitem[Weber(2025)]{weber}\hypertarget{ref-weber}{}Weber, T. A. (2025). \href{https://doi.org/10.1111/sjoe.12564}{Monopoly pricing with unknown demand}. \emph{The Scandinavian Journal of Economics} 127(1), 235--285.

\end{thebibliography}
\end{document}